\documentclass[aps,prapplied,reprint,floatfix,longbibliography]{revtex4-2}
\usepackage{amsmath,amssymb}
\usepackage{graphicx,booktabs}

\newcommand{\chiz}{\chi_0}
\newcommand{\um}{\,$\mu$m}

\begin{document}

\title{Meissner--London susceptibility of superconducting\\ cylinders and cuboids from ultra-thin films to thick samples}

\author{Ruslan Prozorov}
\email{prozorov@ameslab.gov}
\affiliation{Ames National Laboratory, Ames, Iowa 50011, USA}
\affiliation{Department of Physics \& Astronomy, Iowa State University, Ames, Iowa 50011, USA}
\date{24 December 2026}

\begin{abstract}
Extracting the London penetration depth $\lambda$ from the small-amplitude linear magnetic susceptibility $\chi$ requires a calibration function $\chi(\lambda)$ that strongly depends on the sample shape through demagnetizing effects. The problem is most severe for thin samples. Experimental samples are often cuboidal in shape, whereas theoretical calculations are usually performed for discs or infinite slabs exploiting their shape symmetries. We provide accurate closed-form expressions for $\chi(\lambda)$ of cylinders and cuboids, for aspect ratios $d/w$ ($w$ is the smaller lateral dimension, $d$ is the thickness) from ultra-thin films ($d/w=10^{-6}$) to thick samples ($d/w=2.5$), and for all values of $\lambda$. They are based on converged numerical solutions for cylinders. The dimensions of a cuboid are mapped onto the radius of an equivalent cylinder using an analytical form. The mapping agrees with full three-dimensional finite-element solutions to better than $0.7\%$. Finally, we summarize the formulas for different dimensional regimes and precision in a table and provide a calibration procedure to extract intrinsic $\lambda(T)$ from measured $\chi(T)$. 
\end{abstract}

\maketitle

\section{Introduction}
Whole-sample measurements of small-amplitude linear magnetic susceptibility, such as tunnel-diode resonators, microwave cavities, mutual inductance, and ac susceptometers, are a standard way to measure the temperature dependence of the London penetration depth $\lambda(T)$ \cite{prozorov2006,topping2019,mikitik2025}. The signal is proportional to the total magnetic moment $m$. To get $\lambda$ from $m$ one needs the function $\chi(\lambda)$ for the particular shape of the sample. For a cylinder (disc) of radius $a$ and thickness $d$ in a uniform field $\mathbf H=H\hat z$ along its axis we use the notation of Ref.~\cite{prozorov2026films}: $\chi=m/(VH)$ with volume $V=\pi a^2d$. We define the aspect ratio $\delta\equiv d/(2a)$ and the dimensionless ratio $x\equiv\lambda/a$. The ideal diamagnet ($\lambda=0$) has $\chiz=-1/(1-N)$, which defines the effective demagnetizing factor $N$ \cite{prozorov2018}. While the effective $N$ is useful for bulk samples \cite{prozorov2018}, it is not sufficient for thin films, where an actual $\chi(\lambda)$ is required.

Two regimes are usually considered. In thin films ($\delta\ll1$), the response is set by the Pearl length $\Lambda=2\lambda^2/d$ \cite{pearl1964}; a closed form for $\chi(\lambda,d,a)$ valid for $\delta\le0.05$ was given in Ref.~\cite{prozorov2026films}. In bulk samples $\lambda$ is much smaller than both $d$ and $a$ at almost all temperatures, and $\chi$ is linear in $\lambda$,
\begin{equation}
\frac{\chi}{\chiz}=1-\frac{\lambda}{R},\qquad R=\eta(\delta)\,a,\label{eq:linear}
\end{equation}
where the effective dimension $R$ describes flux penetration through all surfaces. Earlier, $R$ was estimated from a model of the surface field \cite{prozorov2000} and later obtained by fitting the initial slope of computed $\chi(\lambda)$ curves \cite{prozorov2021}. Unlike previous works in which $R$ was obtained from the fit, here $R$ follows exactly from the field around the ideal diamagnet and, for bodies with flat faces, from the ideal moment alone.

This study has four aims. (1)~\textit{A wide range of thicknesses}: one consistent description from ultra-thin films ($\delta \sim10^{-6}$) to thick samples ($\delta\approx3$). (2)~\textit{Accurate approximate analytical formulas}: obtained by fitting to converged numerical solutions, checked against independent finite-element calculations (axisymmetric for cylinders, three-dimensional for cuboids). (3)~\textit{Simple analytical approximations that are still accurate}: closed forms good to $2\%$ in $\chi$ at all $\lambda$, and the simplest minimal form for quick estimates. (4)~\textit{Formulas for cuboids}, the most common sample shape. They are the central result of this work (Sec.~\ref{sec:box}). The disc is the building block: its physics can be worked out exactly, and the cuboid is then mapped onto it.

This work continues the series of papers Refs.~\cite{prozorov2000,prozorov2018,prozorov2021,prozorov2023,prozorov2026films,prozorov2026b}, which dealt with the Meissner-London state in superconductors of different shapes. Here we use the following abbreviations: FEM - finite element method. COMSOL - commercial FEM software used here for axisymmetric and full three-dimensional (3D) solutions of the London equation. ALS - axisymmetric London solution, our converged numerical solution for a cylinder (Sec.~\ref{sec:als}). ECM - equivalent-cylinder mapping, which replaces a cuboid with an effective cylinder (Sec.~\ref{sec:box}). CF - closed forms fitted to the ECM. CF-min - a minimal closed form for quick estimates.

\begin{figure*}[tbh]
\includegraphics[width=17cm]{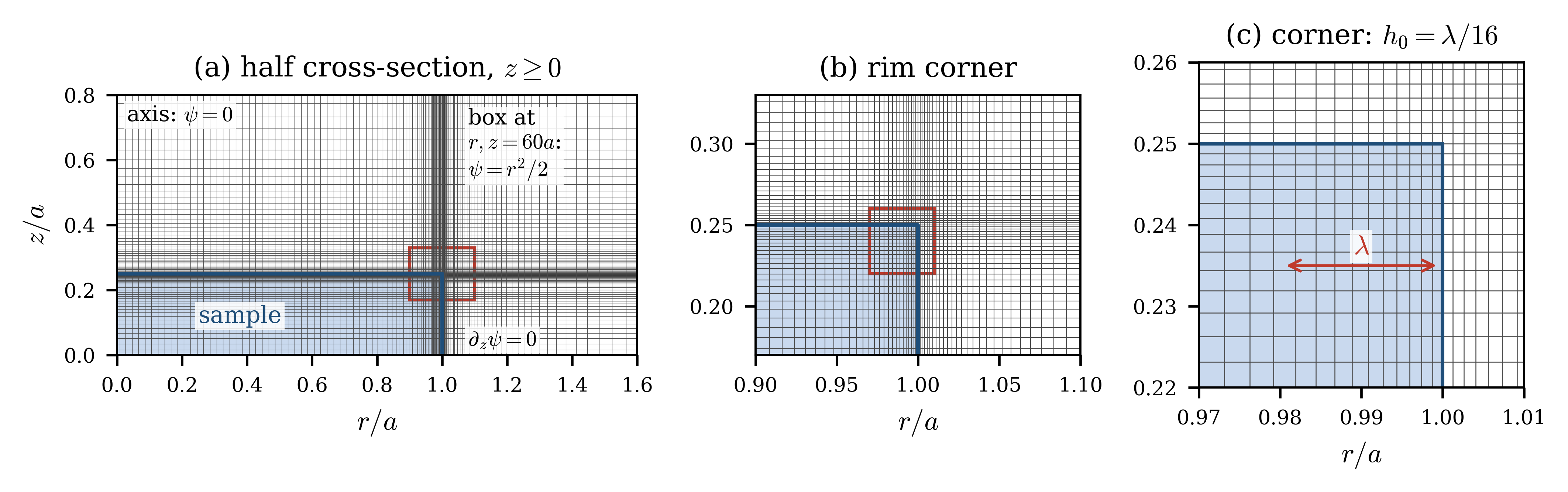}
\caption{Finite-element grid of the ALS for $\delta=0.25$ and $\lambda=0.02a$. (a)~Half cross-section, $z\ge0$, on a rectangular grid in $(s=r^2/2,z)$. Cells start at $h_0=\lambda/16$ (the middle of the three meshes) at the faces and the rim and grow away from them by a factor of 1.08. Boundary conditions: $\psi=0$ on the axis, $\partial_z\psi=0$ on the midplane, and $\psi=r^2/2$ on the outer boundary at $60a$. (b)~Zoom into the rim corner (red box in a). (c)~Further zoom (red box in b); the red arrow shows the length $\lambda$.}
\label{fig:methods}
\end{figure*}

Section~\ref{sec:exact} presents the exact limits. Section~\ref{sec:cyl} discusses cylinders: the numerical reference and closed forms. Section~\ref{sec:box} treats cuboids: the equivalent cylinder, its test against three-dimensional solutions, and the closed forms. Section~\ref{sec:calib} gives the procedure for extracting $\lambda(T)$; Table~\ref{tab:summary} lists which formula to use for each sample. A reader who needs only formulas can go directly to Table~\ref{tab:summary} and Secs.~\ref{sec:cf} and~\ref{sec:cfmin}.

\section{Exact limits}\label{sec:exact}

In the London gauge, the vector potential obeys $\nabla\times\nabla\times\mathbf A+\mathbf A/\lambda^2=0$ inside and $\nabla\times\nabla\times\mathbf A=0$ outside the sample. Three limits of $\chi(\lambda)$ are known exactly.

\textit{Ideal limit.} At $\lambda=0$ the field is fully excluded, and $m_0=-\alpha_0H$ with $\alpha_0=V/(1-N)$.

\textit{Weak screening.} When $\lambda\gg a,d$, the field inside is the applied field, $\mathbf A=\tfrac12\mu_0Hr\,\hat\phi$, and the current is $\mathbf j=-\mathbf A/(\mu_0\lambda^2)$. The moment, $m=\tfrac12\int(\mathbf r\times\mathbf j)_z\,dV=-(H/4\lambda^2)\int r^2\,dV$, gives for a cylinder of any aspect ratio
\begin{equation}
\chi\to-\frac{a^2}{8\lambda^2},\qquad \frac{\chi}{\chiz}\to\frac{(1-N)a^2}{8\lambda^2}.\label{eq:weak}
\end{equation}
This is the same as the film limit $|\chi|\to a^2/(8\lambda^2)$ of Ref.~\cite{prozorov2026films}.

\textit{First order in $\lambda$.} The magnetic Gibbs energy at fixed magnetic field strength $H$ is $\mathcal G=\tfrac12\mu_0\alpha H^2$. When $\lambda$ is small compared to all sample dimensions, the field enters a surface layer of thickness $\lambda$. In first order, this is the same as moving the surface inward by $\lambda$. Hadamard's formula for the variation of a domain \cite{hadamard1908,henrot2018} gives the resulting change, $\delta\alpha=-\lambda\oint h_s^2\,dS$, where $h_s=H_t/H$ is the tangential surface field of the ideal body. This gives Eq.~(\ref{eq:linear}) with
\begin{equation}
R=\frac{\alpha_0}{\oint h_s^2\,dS}=\frac{V}{(1-N)\oint h_s^2\,dS}.\label{eq:R}
\end{equation}
Equation~(\ref{eq:R}) reproduces the known exact results: $R=w/2$ for a slab of thickness $w$ in a parallel field; $R=a/2$ for an infinite cylinder in an axial field ($h_s=1$); and $R=a/3$ for a sphere ($h_s=\tfrac32\sin\theta$, $N=1/3$), the linear coefficient of $1-3(\lambda/a)\coth(a/\lambda)+3\lambda^2/a^2$ \cite{shoenberg1952}. It also shows why $R$ is smaller than any dimension of a flat sample: the field is enhanced near the rim, and it enters squared.

\textit{Faces and side.} For a body bounded by flat faces and a cylindrical side, Eq.~(\ref{eq:R}) can be evaluated without computing $h_s$. By the same Hadamard formula, moving one face outward by $dn$ increases $\alpha_0$ by $dn\int_{\rm face}h_s^2\,dS$. For a cylinder, the side therefore contributes $\partial\alpha_0/\partial a$ and the two flat faces $2\,\partial\alpha_0/\partial d$ to $\oint h_s^2\,dS$ \cite{wangPC}. Writing the ideal moment as $\alpha_0=\tfrac83a^3E(\delta)$, where $E=3\pi\delta|\chiz|/4$ is its ratio to the thin-disc value \cite{mikheenko1993,clem1994,prozorov2026films},
\begin{equation}
\frac aR=\frac1\eta=\underbrace{\frac{E'}{E}}_{\rm faces}+\underbrace{3-\delta\frac{E'}{E}}_{\rm side}=3+(1-\delta)\frac{E'(\delta)}{E(\delta)},\label{eq:Rfaces}
\end{equation}
with $E'=dE/d\delta$. The effective dimension is thus fixed by the ideal susceptibility alone. Equation~(\ref{eq:Rfaces}) gives $a/R=2$ for the infinite cylinder ($E\propto\delta$), and $a/R=3$ for $d=2a$ whatever the form of $E$: like the sphere, this cylinder shrinks into a similar one, and $R=V/S=a/3$. Our boundary-integral values of $R$ (Sec.~\ref{sec:als}), computed from $\oint h_s^2\,dS$ directly, satisfy Eq.~(\ref{eq:Rfaces}) to $3\times10^{-4}$ for $3\times10^{-5}\le\delta\le5$ and give $a/R=3.000004$ at $d=2a$. At $\delta=0.05$ the faces and the side contribute $2.93$ and $2.85$; in thinner discs the face term grows logarithmically [Eq.~(\ref{eq:etathin})] and the side term tends to $3$. For a cuboid $w\times l\times d$, each pair of opposite faces contributes twice the derivative of $\alpha_0$ with respect to their separation,
\begin{equation}
\frac1R=2\Big(\frac{\partial}{\partial w}+\frac{\partial}{\partial l}+\frac{\partial}{\partial d}\Big)\ln\alpha_0,\label{eq:Rboxexact}
\end{equation}
which gives $R=w/6$ for a cube, Eq.~(\ref{eq:cube}) below. For square plates, Eq.~(\ref{eq:Rboxexact}) evaluated from the thickness dependence of the computed ideal moment alone reproduces the boundary-integral $R$ of Sec.~\ref{sec:ecm} to $0.06\%$ for $0.1\le d/w\le3$.

\begin{figure}[tbh]
\includegraphics[width=8.6cm]{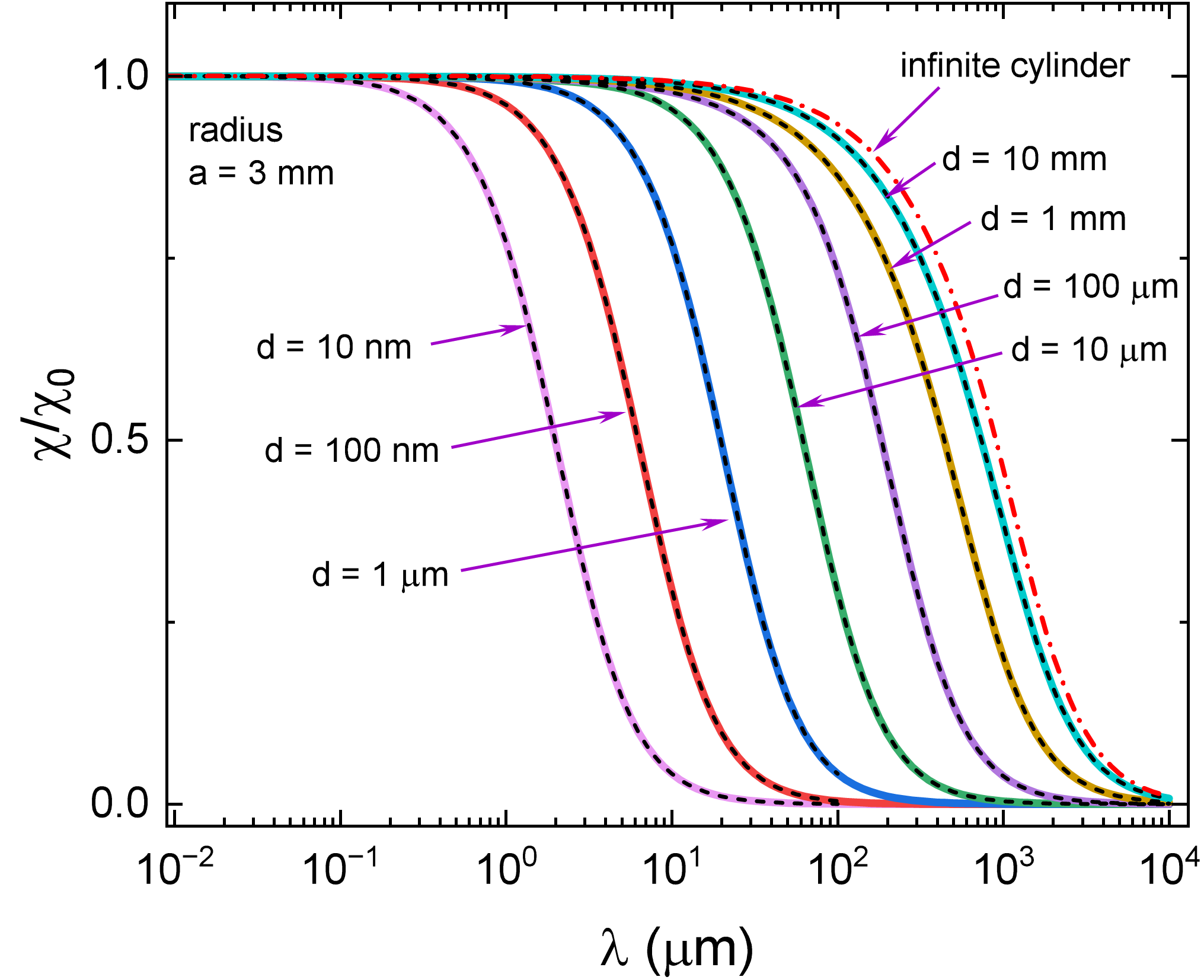}
\caption{Comparison of the ALS (solid colored lines) with axisymmetric COMSOL solutions (black dashed lines) for a disc of radius $a=3$~mm and thicknesses $d=10$~nm, $100$~nm, $1$~$\mu$m, $10$~$\mu$m, $100$~$\mu$m, $1$~mm, and $10$~mm, each normalized by its own $\chiz$. The red dash-dotted line is the infinite cylinder of the same radius in a parallel field.}
\label{fig:comsol}
\end{figure}

\section{Cylinders}\label{sec:cyl}
\subsection{Numerical reference: the axisymmetric London solution}\label{sec:als}
Our reference for cylinders is the axisymmetric London solution (ALS). The London equation is solved for the flux function $\psi=rA_\phi$ by finite elements on a rectangular grid in the variables $s=r^2/2$ and $z$, which is refined toward the faces and the rim (Fig.~\ref{fig:methods}). The outer boundary is set at $60a$, where $\psi=\mu_0Hr^2/2$. Each $\chi(\lambda)$ is computed on three meshes with smallest cells $\lambda/10$, $\lambda/16$, and $\lambda/25$ and extrapolated. On each mesh the deficit $1-\chi/\chiz$ is measured against the $\lambda\to0$ solution on the same mesh, which cancels the discretization error of the exterior field. The absolute $|\chiz|$ is taken from a boundary-integral solution of the ideal diamagnet for the screening current, verified independently by COMSOL (much slower). Our ALS script produces $|\chi|=|\chiz|\,\chi/\chiz$ for any $a$, $d$, and $\lambda$ in seconds per point.

We checked the ALS against independent COMSOL calculations (axisymmetric $A$-formulation, $\chi$ from the vector potential, as in Ref.~\cite{prozorov2021}) for a disc of radius $a=3$~mm and thicknesses from $10$~nm to $10$~mm, that is, $1.7\times10^{-6}\le\delta\le1.7$ (Fig.~\ref{fig:comsol}). For $d=1~\mu$m to $1$~mm, the absolute $\chi$ agrees to better than $0.2\%$ for $10^{-3}a\le\lambda\le a$, and the deficit $1-\chi/\chiz$, each normalized by its own $\chiz$, to better than $0.4\%$ ($0.15\%$ for $\delta\ge0.05$). The COMSOL $|\chiz|$ is lower than ours by a constant $0.04$--$0.08\%$, which we attribute to the finite COMSOL domain and mesh. Because the two calculations are completely independent, we use the ALS as the reference in the rest of the paper.

\subsection{Closed forms}\label{sec:cylcf}
\textit{Ideal susceptibility and effective dimension.}  We computed $N$ and $R$ from the ideal solution for $10^{-5}\le\delta\le20$ and fitted them with closed forms that contain the exact limits. For the ideal susceptibility (see also Refs.~\cite{brandt1994b,brandt1998,chen1991} for thin and thick discs and cylinders),
\begin{equation}
\begin{split}
|\chiz|=\frac1{1-N}=1&+\frac{4}{3\pi\delta}+\frac{4}{\pi^2}\,\frac{\ln(1+q_0/\delta)}{1+q_1\delta^{q_2}}\\
&+\frac{q_3\,\delta^{q_4}}{1+q_5\,\delta^{1+q_4}},
\end{split}\label{eq:chi0fit}
\end{equation}
with $q_0=0.15611$, $q_1=2.02313$, $q_2=1.39539$, $q_3=0.36583$, $q_4=0.08223$, $q_5=1.58687$. For thin discs it tends to $4/(3\pi\delta)$ \cite{mikheenko1993,clem1994} with the logarithmic correction of Eq.~(\ref{eq:Ethin}) below \cite{brandt2001,prozorov2026films}; for long cylinders it tends to $1$. It reproduces the numerical $1/(1-N)$ to $0.01\%$ over the entire range. Our ideal values also agree with an independent hydrodynamic calculation by J.~N.~Newman. At $\lambda=0$ the exterior problem is potential flow past a rigid body, and $\alpha_0=V+A_z$, where $A_z$ is the axial added mass divided by the fluid density $\rho$. Because the perturbation potential is odd in $z$, the upper half of the disc is a cylinder of draft $T=d/2$ heaving impulsively in a free surface, for which Newman tabulated the added mass $M(0)$, in units of $\rho a^3$, for $1/16\le T/a\le8$ \cite{newman1985}. With $T/a=\delta$, $E=3\alpha_0/(8a^3)=(3/8)[2M(0)+2\pi\delta]$. Our values reproduce all eight entries of his Table~1 within his stated three decimals (the largest difference, $1\times10^{-4}$ in $M(0)$, is at $T/a=1/4$), and extrapolating our numerical values (not the fit, which is valid up to $\delta=20$) as in his Eq.~(20) gives his semi-infinite-cylinder limit, $M(0)\to2.064$, that is, $|\chiz|\simeq1+2.064/(\pi\delta)$ for long cylinders. For the effective dimension,
\begin{equation}
\begin{split}
\frac1\eta=\frac3\pi\Big[\ln\Big(1+\frac\pi\delta\Big)&+\frac{\pi-1}{1+p_0\delta^{p_1}}\Big]+\frac{2\,\delta^{p_2}}{p_3+\delta^{p_2}},
\end{split}\label{eq:etafit}
\end{equation}
with $p_0=1.67779$, $p_1=0.69207$, $p_2=0.81154$, $p_3=1.27446$, accurate to $0.04\%$. The two fits were made independently; they satisfy the exact relation, Eq.~(\ref{eq:Rfaces}), to $0.15\%$ for $\delta\ge10^{-3}$. For thinner discs the derivative of Eq.~(\ref{eq:chi0fit}) is not accurate enough, and Eq.~(\ref{eq:etafit}) should be used for $R$. It tends to the exact thin-disc limit, Eq.~(\ref{eq:etathin}) below, as $\delta\to0$, and to $\eta=1/2$ (infinite cylinder) as $\delta\to\infty$. The fitted $\eta$ of Ref.~\cite{prozorov2021} is $7$--$10\%$ too large for $0.1\le\delta\le1$ and fails for thin samples, where it becomes negative below $\delta\approx10^{-4}$. The reason is the corner term discussed next: it reduces the slope fitted at finite $\lambda$, which makes the fitted $\eta$ too large. Its fit for $N$ remains accurate for thin discs, but differs by $1\%$ in $1-N$ at $\delta\approx1$.

\textit{Corner term and thick samples.} At finite $\lambda$ the first correction to Eq.~(\ref{eq:linear}) is not quadratic. Near the right-angle rim the ideal tangential field diverges as $h_s\simeq\mathcal A_c\,(a/\rho)^{1/3}$, where $\rho$ is the distance from the corner \cite[Sec.~2.11]{jackson1999}. Within $\rho\lesssim\lambda$ the shifted-surface picture of Sec.~\ref{sec:exact} fails. Since $h_s^2\propto\rho^{-2/3}$, this region adds a term of order $\lambda^{4/3}$ to the energy, smaller than the linear term by $(\lambda/a)^{1/3}$ \cite{prozorov2026films}. Its coefficient follows from the two-dimensional London problem of a right-angle wedge, which we solved numerically; it contains a universal constant, $k_w=0.1466\pm0.0005$. The result is
\begin{equation}
\frac{\chi}{\chiz}=1-\frac{x}{\eta}+c\,x^{4/3}+O(x^2),\qquad c=\frac{9k_w\mathcal A_c^2}{\delta\,|\chiz|},\label{eq:corner}
\end{equation}
where the amplitude $\mathcal A_c(\delta)$ comes from the ideal solution. A closed form for $c$, exact in the thin limit, is
\begin{equation}
c(\delta)=\frac{0.5589\,\delta^{-1/3}}{1-0.2401\,\delta^{1/3}+1.2587\,\delta^{2/3}}\label{eq:cfit}
\end{equation}
($2\%$ for $10^{-3}\le\delta\le10$). The correction is positive: at the corner the field is rounded on the scale $\lambda$, so less volume is penetrated than the shifted-surface picture predicts. Relative to the linear term it is $c\,\eta\,x^{1/3}$, for example $2\%$ at $\delta=0.1$ and $\lambda=10^{-3}a$. It decreases only as the cube root of $\lambda$, so the linear law alone is not sufficient even for bulk samples. A rounded edge of radius $r_f$ removes the divergence on scales $\rho<r_f$. For $\lambda\ll r_f$ the $\lambda^{4/3}$ term is replaced by an ordinary power series, while for $r_f\ll\lambda$ the corner behaves as sharp. Real edges are rough or chipped on the micron scale, so the sharp-corner result applies for $\lambda$ above that scale.

Adding the next term gives the formula for thick samples,
\begin{equation}
\frac{\chi}{\chiz}=1-\frac{x}{\eta}+c\,x^{4/3}-b\,x^2,\qquad x=\frac\lambda a,\label{eq:thick}
\end{equation}
with $\eta$ and $c$ from Eqs.~(\ref{eq:etafit}) and (\ref{eq:cfit}), and
\begin{equation}
b(\delta)=-1-\frac{p_4\,\delta^{-p_5}}{1+(p_6/\delta)^{p_7}}\label{eq:bfit}
\end{equation}
with $p_4=1.7763$, $p_5=0.5934$, $p_6=0.0798$, $p_7=2.3963$, fitted to the ALS for $0.05\le\delta\le3$. For the infinite cylinder, $\chi/\chiz=1-2x\,I_1(1/x)/I_0(1/x)$ \cite{shoenberg1952} gives $\eta=1/2$ and $b=-1$, which is the limit of Eq.~(\ref{eq:bfit}). For $\delta\ge0.03$ and $\lambda\le\min(0.1a,0.2d)$, Eq.~(\ref{eq:thick}) gives the deficit $1-\chi/\chiz$ to $0.3\%$ for $0.05\le\delta\le2$ and to $0.5\%$ at $\delta=0.03$ and $3$, down to the smallest $\lambda$ computed, $3\times10^{-4}a$. For $\delta>3$, $b(\delta)$ is an extrapolation of the fit. For a millimeter-sized crystal, this range covers $\lambda\le100$\um, that is, all temperatures except within $\sim10^{-5}T_c$ of the transition.

\textit{A note on a proposed $\lambda^{2/3}$ edge term.} A different nonanalytic edge term has been proposed by G.~P.~Mikitik \cite{mikitik2025}. At a right-angle edge, the surface current of the ideal diamagnet diverges as $\rho^{-1/3}$ \cite{brandtmikitik2000}. Cutting off this divergence at $\rho\sim\lambda$ gives a negative correction to $\chi$ proportional to $\lambda^{2/3}$, with a coefficient of order unity. For $\lambda\ll a$, such a term would exceed the linear one and would make $R$ ill-defined for thin plates. We do not find it. For a length $R_{\rm crn}$ of the order of $a$ in that estimate, a term $(\lambda/R_{\rm crn})^{2/3}$ would be several times larger than the linear term at $\lambda=3\times10^{-4}a$, whereas Eq.~(\ref{eq:thick}), with its positive $\lambda^{4/3}$ term, reproduces the ALS deficit to $0.5\%$ there for $0.03\le\delta\le3$. Independent finite-element calculations for cylinders with $0.05\le\delta\le3$ also show no such curvature for $\lambda/a\ge10^{-3}$; they find that the vector potential saturates only within $\sim\lambda/10$ of the edge, much closer than the cutoff assumed in the argument \cite{grant2026}. Both estimates refer to the same quantity, $\chi$; they differ in method. An estimate from the current in the corner region, which is proportional to $h_s$, gives $\int_0^\lambda\rho^{-1/3}d\rho\propto\lambda^{2/3}$ and depends on how the cutoff is modeled. The susceptibility follows from the energy of the screened state, which is stationary with respect to errors in the field and involves $h_s^2$; the corner region contributes $\lambda\int_0^\lambda h_s^2\,d\rho\propto\lambda^{4/3}$. For rounded edges with $r_f\gg\lambda$ both estimates give an analytic dependence on $\lambda$.

\textit{Thin cylinders.} In a thin disc ($\delta\ll1$) the ideal sheet current is $j_s\propto x/\sqrt{1-x^2}$ \cite{mikheenko1993,clem1994}. Its contribution from the faces to $\oint h_s^2dS$ diverges logarithmically at the rim, and the divergence is cut off at a distance $\sim d$, where the field wraps around the edge of the plate. This edge problem can be solved exactly by conformal mapping \cite{driscoll2002}, which gives an effective cutoff length $\epsilon_0=d\,e^{-\pi}/(4\pi)$ and
\begin{equation}
\frac{a}{R}=\frac1\eta=\frac3\pi\Big[\ln\frac\pi\delta+\pi-1\Big]=\frac3\pi\ln\frac{53.49\,a}{d},\label{eq:etathin}
\end{equation}
with corrections of order $\delta\ln^2\delta$, given in Eq.~(\ref{eq:eta2}) below. It agrees with the ALS to $0.02\%$ at $\delta=10^{-5}$, $0.2\%$ at $10^{-3}$, and $1.2\%$ at $10^{-2}$. Through Eq.~(\ref{eq:Rfaces}), Eq.~(\ref{eq:etathin}) also fixes the finite-thickness correction of the ideal susceptibility: with $E(0)=1$, $E'\simeq(3/\pi)[\ln(\pi/\delta)-1]$ integrates to
\begin{equation}
E\simeq1+\frac3\pi\,\delta\ln\frac\pi\delta,\qquad |\chiz|\simeq\frac{4}{3\pi\delta}+\frac{4}{\pi^2}\ln\frac\pi\delta,\label{eq:Ethin}
\end{equation}
with corrections of order $\delta^2\ln^2\delta$ in $E$. Haoyu~Wang obtained Eq.~(\ref{eq:Ethin}) independently, by matching the field of a zero-thickness disc to the conformal-map solution of the rim problem, and his moments, computed by reciprocity to avoid subtracting nearly equal numbers, approach the constant $\pi$ to $2\times10^{-8}$ at $\delta=10^{-10}$ (private communication \cite{wangPC}). His axisymmetric calculation agrees with our boundary-integral $E(\delta)$ to $2\times10^{-8}$ for $10^{-5}\le\delta\le10^{-3}$ and to $10^{-7}$ up to $\delta=2$; at small $\delta$ this absolute accuracy of $E$ limits our own values to three digits in the constant. (The interpolation of $E(\delta)$ in Ref.~\cite{prozorov2026films} expands with $3.55$ in place of $\pi$, which changes $E$ by at most $1.2\times10^{-4}$ for $\delta\le10^{-3}$.)

The next order is also known. Haoyu~Wang showed that if the radius is reduced as the thickness grows, $a\to a[1-(\delta/\pi)\ln(\pi/\delta)]$ to leading order, so as to remove the $\delta\ln\delta$ displacement of the rim, the rescaled moment has no logarithmic terms to order $\delta^2$; scaling back to the original radius then gives the coefficient of $\delta^2\ln^2\delta$ in $E$ exactly as $3/\pi^2$, and, since the constant under the logarithm in Eq.~(\ref{eq:Ethin}) is $\pi$, also the coefficient of $\delta^2\ln\delta$. He also derived the remaining constant, $9/(4\pi^2)$, from the second variation of the rescaled moment, evaluated with Green's identity and the same rim map, and his high-precision moments, $10^{-10}\lesssim\delta\le2\times10^{-3}$, confirm it to $10^{-7}$ (private communication \cite{wangPC}). With $\mathcal L=\ln(\pi/\delta)$,
\begin{equation}
E=1+\frac3\pi\,\delta\mathcal L+\frac{3}{\pi^2}\,\delta^2\Big(\mathcal L^2+\mathcal L+\frac34\Big)+o(\delta^2),\label{eq:E2}
\end{equation}
accurate to $0.02\%$ for $\delta\le0.03$. Inserted in Eq.~(\ref{eq:Rfaces}), it gives the next term of Eq.~(\ref{eq:etathin}),
\begin{equation}
\frac aR=\frac3\pi\big(\mathcal L+\pi-1\big)+\frac{3\delta}{\pi^2}\Big[-\mathcal L^2+(3-\pi)\mathcal L+\pi+\frac12\Big],\label{eq:eta2}
\end{equation}
with corrections of order $\delta^2\ln^3\delta$. Equation~(\ref{eq:eta2}) agrees with our boundary-integral $R$ to $3\times10^{-6}$ for $\delta\le10^{-3}$ and to $0.02\%$ up to $\delta=0.05$, compared with $0.2\%$ and $4\%$ for Eq.~(\ref{eq:etathin}). So $R$ does not go to zero for thin samples; it decreases only logarithmically. For $a=3$~mm, $R=262$, $326$, and $433$\um\ for $d=1$, $10$, and $100$\um. In this limit, Eq.~(\ref{eq:linear}) holds only for $\lambda$ well below $d$, and the curvature of $\chi(\lambda)$ is set by $\lambda/d$, not by $\lambda/a$.

For a thin disc with any $\lambda/d$ (but $\Lambda\ll a$) the same argument applies to the ideal plate replaced by a London plate. Away from the rim the faces carry the slab solution with the surface Pearl length $\Lambda_s=\lambda\coth(d/2\lambda)$. The rim problem defines an effective cutoff length $\epsilon(\lambda/d)$, and
\begin{equation}
1-\frac{\chi}{\chiz}=\frac{3\Lambda_s}{\pi a}\Big[\frac{1}{\eta(\delta)}\frac{\pi}{3}+\ln\frac{\epsilon_0}{\epsilon(\lambda/d)}\Big].\label{eq:matched}
\end{equation}
The cutoff changes from $\epsilon\simeq1.1$--$1.3\,\epsilon_0$ for $\lambda\ll d$ (the excess is the corner correction) to $\epsilon\to0.053\,\Lambda_s$ in the Pearl limit $\lambda\gg d$; a closed form is Eq.~(\ref{eq:epsfit}) below. Equation~(\ref{eq:matched}) agrees with the ALS to $0.6\%$ for $\delta\le0.03$ and $\Lambda_s/a\le3\times10^{-3}$. It is the leading term in $\Lambda_s/a$ and becomes too large at larger $\Lambda_s$, by $1.2\%$ at $\Lambda_s/a=6\times10^{-3}$ and by $2\%$ at $10^{-2}$. Multiplying its right-hand side by $(1-2.2\,\Lambda_s/a)$ keeps the agreement at $0.6\%$ up to $\Lambda_s/a=10^{-2}$ and within $1\%$ up to $2\times10^{-2}$.

\textit{Where the descriptions meet.} For $\delta\le0.03$ the film model of Ref.~\cite{prozorov2026films} gives the deficit to $1.1\%$ for all $\lambda\ge10^{-3}a$, including the Pearl regime, while Eq.~(\ref{eq:thick}) fails once $\lambda$ approaches $d$; for $\delta\le0.01$ it is accurate to $0.5\%$ only for $\lambda\lesssim0.05d$. At $\delta=0.05$ the film model is within $1.1\%$. At $\delta=0.1$, outside its stated range, it deviates by up to $3\%$ for $\lambda/d\approx0.05$--$0.3$, while Eq.~(\ref{eq:thick}) is accurate to $0.1\%$. The two descriptions overlap for $0.03\le\delta\le0.05$; there Eq.~(\ref{eq:thick}) is better for $\lambda\le0.2d$ and the film model beyond. Below $\lambda\approx10^{-3}a$ ($\lambda\ll d$) the deficit of the film model approaches its own initial slope, which lies $1.5$--$3\%$ below Eq.~(\ref{eq:Rfaces}); at $\lambda=10^{-4}a$ it is low by $1.5\%$ at $\delta=0.03$ and $1.1\%$ at $\delta=0.05$. In this range Eq.~(\ref{eq:thick}) should be used. One more restriction applies to the film model when $\Delta\lambda$, rather than $\chi$, is needed. Its closed form switches between two branches where the effective Pearl length of Ref.~\cite{prozorov2026films} changes sign, at $\lambda=0.4168\,d$. Both branches contain the edge logarithm, so near this point $\chi$ varies as $z\ln(1/|z|)$, with $z\propto\lambda-0.4168\,d$: $\chi$ is continuous and accurate, but its slope diverges logarithmically. The London response itself is smooth there, because $|\chi|$ is a positive sum of terms $1/(s+\lambda^2)$ with $s\ge0$. For $\delta=0.017$, $\Delta\lambda$ obtained with the film model between $\lambda=0.410\,d$ and $0.420\,d$ is $22\%$ too small, although $\lambda$ itself is off by only $0.5\%$ \cite{wangPC}. The slope of the film model is in error by several percent for $0.33\lesssim\lambda/d\lesssim0.46$ and by $20$--$40\%$ close to $\lambda=0.42\,d$; for $\lambda\ge0.5\,d$ it is accurate to $0.3\%$ for $\delta\le0.017$. For $\Delta\lambda$ at $0.33\lesssim\lambda/d\lesssim0.46$, Eq.~(\ref{eq:matched}) (for $\delta\lesssim0.01$) or the ALS should be used.

\textit{Full range.} For $\lambda\gtrsim a$ the response approaches Eq.~(\ref{eq:weak}), which depends on the shape only through $1-N$. It is reached within $1\%$ for $\lambda\gtrsim0.5a$ in thin discs ($\delta=0.003$) and for $\lambda\gtrsim3.5a$ at $\delta=1$. Between the two limits the curve does not follow the slab form, $\chi/\chiz=1-(\lambda/R)\tanh(R/\lambda)$, or the infinite-cylinder form, where a single length sets the response at all $\lambda$. For a finite body the large-$\lambda$ coefficient is unrelated to $R$, and fitting the tanh form to computed curves, as in Ref.~\cite{prozorov2021}, gives $\lambda$ with errors of $20$--$50\%$ for $\lambda\gtrsim a$. A form with both exact limits, $\chi/\chiz=[1+x/\eta-c\,x^{4/3}+8x^2/(1-N)]^{-1}$, still errs by $15$--$19\%$ in $\lambda$ at $\lambda\approx(0.03$--$0.3)a$. Adding cross terms with fitted coefficients [Eq.~(\ref{eq:padebox}) of Sec.~\ref{sec:cf}] brings this to about $2\%$ in $\chi$ ($2.2\%$ for $0.05\le\delta\le2$), but not to the level of Eq.~(\ref{eq:thick}). For $0.1a\lesssim\lambda\lesssim3a$ in thick samples we therefore use the ALS. Importantly, for bulk samples, this range of $\lambda$ corresponds to temperatures within $\sim10^{-5}T_c$ of the transition.

\section{Cuboids}\label{sec:box}
\subsection{Equivalent cylinder at small $\lambda$}\label{sec:ecm}

Experimental samples, especially single crystals, are usually platelets or bars, $w\times l\times d$ with $w\le l$ and the field along $d$. There is no closed-form solution for a rectangular sample at any $\lambda$. However, Eq.~(\ref{eq:R}) holds for any shape, and the cylinder results of Sec.~\ref{sec:cyl} can be used once the cuboid is replaced by an equivalent cylinder. We must define what ``equivalent'' means. A cylinder has two free dimensions, so it can match two properties of the cuboid. For thick samples we match $\chiz$ and $R$; this fixes the response for $\lambda\ll w$, including its absolute value. For thin plates, we match the normalized response $\chi/\chiz$, on which $\Delta\lambda$ depends, and obtain the absolute value separately. In both cases $\chi=m/(HV)$, with $V=wld$ for the cuboid and $V=\pi a_e^2d_e$ for the cylinder.

\begin{figure}[tb]
\includegraphics[width=8.6cm]{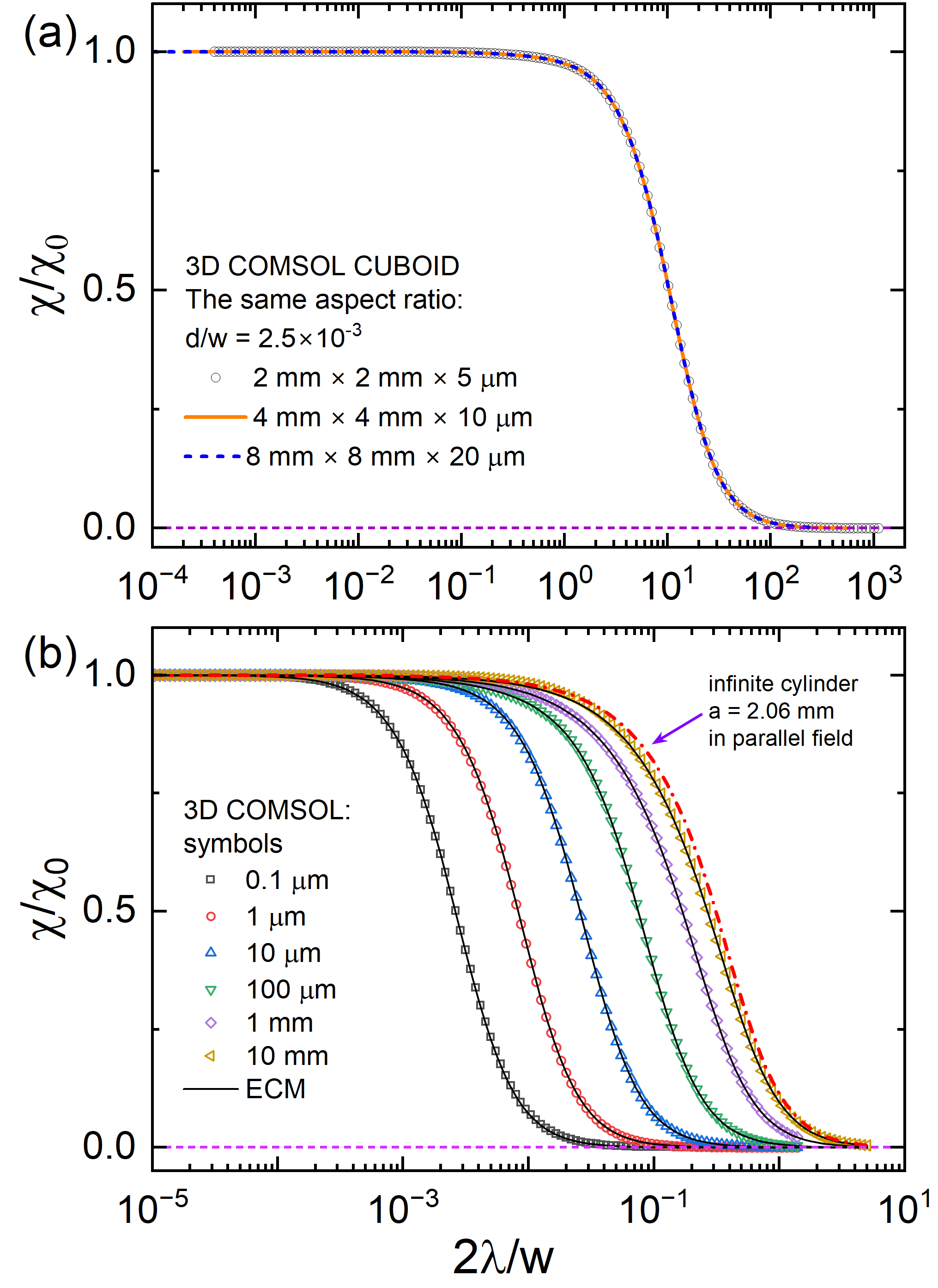}
\caption{Three-dimensional COMSOL solutions for cuboids, field along $d$. (a)~Scaling: $\chi/\chiz$ versus $2\lambda/w$ for three cuboids of the same shape, $d/w=2.5\times10^{-3}$ ($2\times2$~mm$^2\times5~\mu$m, $4\times4$~mm$^2\times10~\mu$m, and $8\times8$~mm$^2\times20~\mu$m). (b)~$4\times4$~mm$^2$ cuboids with $d=0.1~\mu$m to $10$~mm. Symbols: COMSOL. Solid black lines: ECM. Red dash-dotted line: infinite cylinder of radius $a=2.06$~mm in a parallel field, which represents an infinitely long $4\times4$~mm$^2$ bar (Sec.~\ref{sec:alllam}).}
\label{fig:cuboid3D}
\end{figure}

\textit{Ideal cuboid.} At $\lambda=0$ we computed $\chiz$ and $R$ of the cuboid from a boundary-integral solution, in which the screening currents are represented by a surface charge on panels that become smaller toward all twelve edges. The uncertainty of $|\chiz|$ and $R$ is about $0.1\%$ for $d/w\ge0.1$ and $0.7\%$ at $d/w=0.05$. The surface integral $\oint h_s^2\,dS$ was obtained from the change of $|m_0|$ under a uniform inward shift of all faces, that is, from Hadamard's formula of Sec.~\ref{sec:exact}. For a cube, $|\chiz|=1.637$, compared with $1.64$ from three-dimensional finite elements \cite{prozorov2018}. Moving the surface of a cube inward gives a smaller cube, so $\oint h_s^2dS=|\chiz|S$ and
\begin{equation}
R=V/S=w/6.\label{eq:cube}
\end{equation}
This holds for any body whose shrunken copies are similar to it (for the sphere and for the cylinder with $d=2a$, $R=a/3$), and it is the cube case of Eq.~(\ref{eq:Rboxexact}); the numerical result agrees with Eq.~(\ref{eq:cube}) to $10^{-6}$. On the eight horizontal edges the field is perpendicular to the edge. They are right-angle wedges, and the corner term of Sec.~\ref{sec:cylcf} applies with an amplitude that varies along the edge and vanishes at the vertices. On the four vertical edges the field is parallel to the edge. There is no singular field, and these edges contribute only at order $\lambda^2$.

\textit{Thick cuboids.} The cylinder with the same $|\chiz|$ and $R$ as the cuboid also reproduces its $\lambda^{4/3}$ edge coefficient to $1$--$4\%$, although this was not imposed. This corresponds to an error in $\lambda$ below $0.2\%$ for $\lambda\le0.01w$. For $1\le l/w\le2$ and $0.05\le d/w\le3$,
\begin{equation}
a_e=\frac{wl}{w+l}\,(1+f_a),\qquad d_e=\kappa\,d,\label{eq:box}
\end{equation}
with $u=\ln(d/w)$, $s=1-w/l$,
\begin{equation}
\begin{split}
f_a&=\alpha_0+\alpha_1u+\alpha_2u^2+s(\alpha_3+\alpha_4u+\alpha_5u^2)\\&\quad+s^2(\alpha_6+\alpha_7u),\\
\kappa&=\kappa_0+\kappa_1u+\kappa_2u^2+s(\kappa_3+\kappa_4u)+\kappa_5s^2,
\end{split}\label{eq:boxfit}
\end{equation}
$\alpha_{0\dots7}=0.02066$, $-0.00701$, $-0.00126$, $0.01209$, $-0.00355$, $-0.00113$, $-0.07368$, $0.04147$ and $\kappa_{0\dots5}=0.93061$, $-0.01243$, $-0.00159$, $0.02143$, $0.00701$, $-0.0847$. With $\delta_e=d_e/(2a_e)$ in Eqs.~(\ref{eq:chi0fit}) and (\ref{eq:etafit}), Eq.~(\ref{eq:box}) reproduces $|\chiz|$ and $R$ of the cuboid to $0.2\%$ for $d/w\ge0.1$ and to $0.6\%$ at $d/w=0.05$. The corrections are small: the constants $a_e=1.0135\,wl/(w+l)$ and $d_e=0.937\,d$ already give $|\chiz|$ to $1.8\%$ and $R$ to $2.6\%$. This is a simple rule for thick cuboids: use these constants in the cylinder formulas of Sec.~\ref{sec:cylcf}. The scale $wl/(w+l)$ is twice the area-to-perimeter ratio of the cross section; it is exact for a long bar, where $R\to wl/[2(w+l)]$.

The usual choices are much worse. Over the same range, the cylinder of equal perimeter, $a=(w+l)/\pi$ with the thickness of the cuboid, overestimates $R$ by $20$--$39\%$ and $|\chiz|$ by $3$--$31\%$. The cylinder of equal area overestimates $R$ by $9$--$19\%$, and the inscribed cylinder underestimates $|\chiz|$ by up to $26\%$. Since $\Delta\lambda\propto R$, an error in $R$ goes directly into $\Delta\lambda$. The previously derived cuboid formula, $N=4ab/[4ab+3c(a+b)]$, for a $2a\times2b\times2c$ box \cite{prozorov2018} gives $N$ to about $0.03$. But since $|\chiz|=1/(1-N)$, it overestimates $|\chiz|$ by $6$--$9\%$ at $d/w=0.5$ and by $23$--$35\%$ for $d/w\le0.1$. For a thin square it tends to $|\chiz|=\tfrac23w/d$ instead of $0.4547\,w/d$ \cite{chen2014}.

\textit{Thin plates.} For $d/w<0.05$ the cylinder is chosen to reproduce $\chi/\chiz$. The physics is that of Eq.~(\ref{eq:matched}). For a thin plate of any shape, $1-\chi/\chiz=\Lambda_sB\ln(\ell/\epsilon)$. Here $B$ and $\ell$ are properties of the two-dimensional sheet, while the rim length $\epsilon(\lambda/d)$ depends only on the local edge problem and is the same for a disc and a rectangle. Since $\epsilon\to0.053\,\Lambda_s$ in the Pearl limit, a plate of thickness $d$ responds like a sheet with the equivalent Pearl length $\Lambda^*=\epsilon(\lambda/d)/0.053$. This length is $0.065\,d$ for $\lambda\ll d$ and tends to $\Lambda_s$ for $\lambda\gg d$. The equivalent disc therefore has $d_e=d$ and the radius $a_e=a_{\rm loc}(\Lambda^*)$, at which a sheet disc has the same response as the sheet rectangle at $\Lambda^*$; it follows from the sheet response functions of Ref.~\cite{prozorov2026films}. For a square, $a_{\rm loc}$ changes slowly, from $0.504\,w$ for $\Lambda\to0$ to $0.525\,w$ for $\Lambda\gtrsim w$. The constant $a_r=w[0.735-0.222(w/l)^{1.32}]$ of Ref.~\cite{prozorov2026films} is a compromise over all $\Lambda$. With $\Lambda^*=0.065\,d$ this disc reproduces $R$ of the cuboid to $0.3\%$ at $d/w=0.05$ (with the constant $a_r$: $1.1\%$).

In the thin regime the cuboid and its cylinder have only $\chi/\chiz$ in common. The susceptibility of the cuboid is
\begin{equation}
\begin{split}
\chi_{\rm rect}(\lambda)&=\chiz^{\rm rect}\left(\frac{\chi}{\chiz}\right)_{\rm disc},\\
|\chiz^{\rm rect}|&=\frac{m_0}{Hwld}\,\frac{|\chiz(\delta_e)|}{4/(3\pi\delta_e)},
\end{split}\label{eq:rectchi0}
\end{equation}
where $m_0=(\pi/4)w^2lH[1-0.548\,w/l+0.126\,(w/l)^2]$ is the ideal moment of the rectangular sheet ($0.17\%$) \cite{prozorov2026films}. The second factor is the finite-thickness correction of the disc; it tends to $1$ for $d\to0$ and reproduces $|\chiz|$ of the cuboid to $0.3\%$ at $d/w=0.05$--$0.1$. For a thin plate $|\chiz|\propto m_0/V\propto w/d$: the moment grows as the cube of the lateral size and the volume only as its square. Therefore, the rectangle has a larger $|\chiz|$, even though its volume is larger than that of its disc. For example, for a $2.4\times2.8$~mm$^2$ film of thickness $31$~nm, $|\chiz^{\rm rect}|=37\,878$, while the disc ($a_r=1.329$~mm) has $|\chiz|=36\,403$. A disc with the $|\chiz|$ of the rectangle ($a=1.383$~mm) would give $\chi/\chiz$ wrong by about $4\%$ in $\lambda$.

\subsection{All $\lambda$: a cylinder that changes with $\lambda$}\label{sec:alllam}
\begin{figure*}[tb]
\includegraphics[width=14cm]{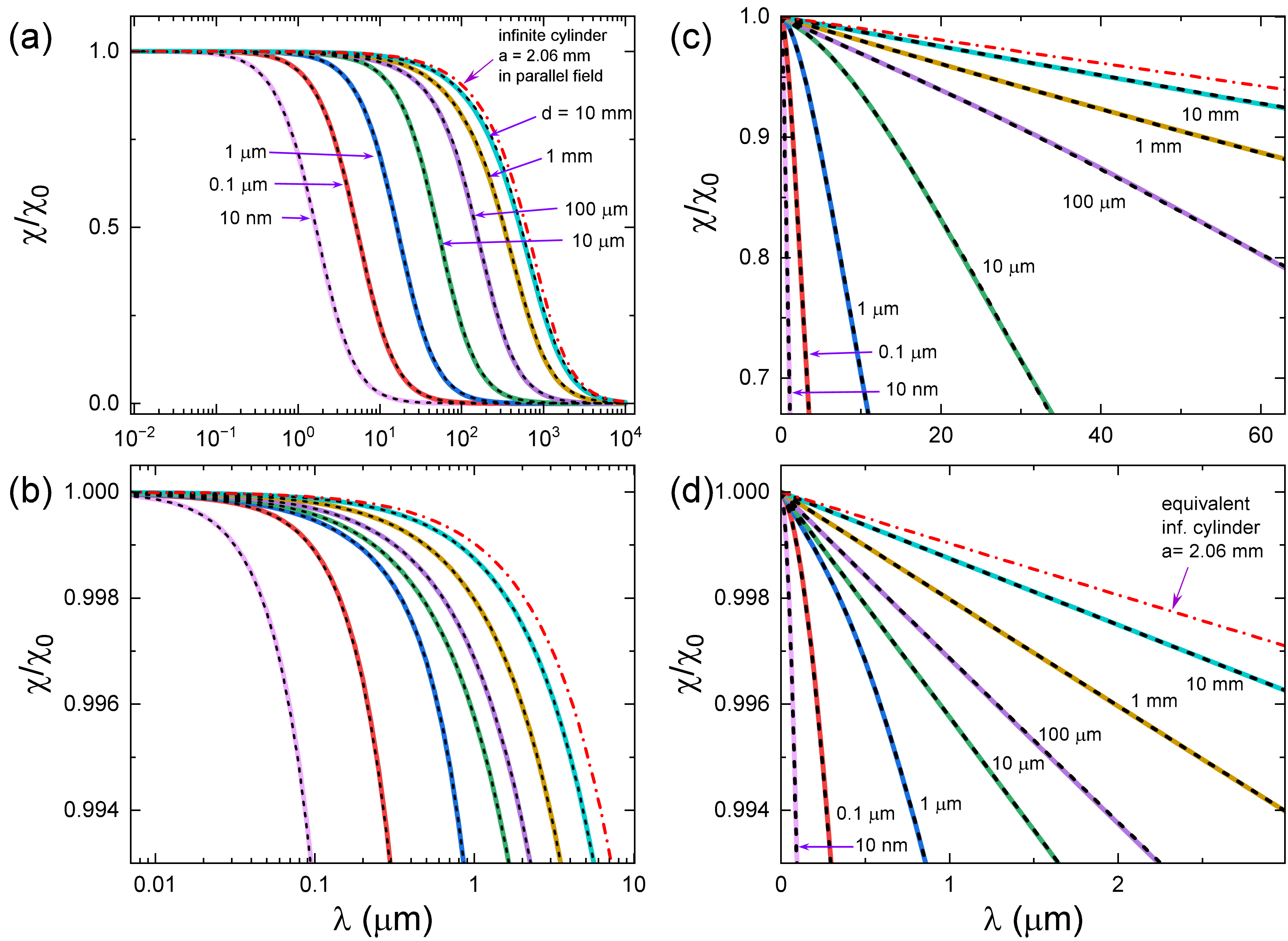}
\caption{Composite closed form (CF), Eqs.~(\ref{eq:best}) and (\ref{eq:blend}) (black dashed lines), compared with the ECM (solid colored lines) for $4\times4$~mm$^2$ cuboids with $d=10$~nm to $10$~mm. Left column: logarithmic $\lambda$ scale, (a)~full range and (b)~magnified near $\chi/\chiz=1$. Right column: linear $\lambda$ scale, (c)~and (d)~the range that matters for $\Delta\lambda$. The red dash-dotted line is the infinite cylinder of radius $a=2.06$~mm in a parallel field, which represents an infinitely long $4\times4$~mm$^2$ bar (Sec.~\ref{sec:alllam}).}
\label{fig:CF}
\end{figure*}

The mappings above are exact at small $\lambda$ but not beyond. A whole-sample measurement, however, follows $\chi$ up to $T_c$, where $\lambda$ becomes comparable to the sample size. For $\lambda$ much larger than any dimension, the response is again exact. Inside a prism with cross section $S$ and the field along its axis, the field equals the applied field. The vector potential $\mathbf A=\mu_0H\,\nabla\times(\psi\hat z)$, with $-\nabla^2\psi=1$ in $S$ and $\psi=0$ on its boundary, already satisfies the London gauge ($\nabla\cdot\mathbf A=0$, $\mathbf A\cdot\mathbf n=0$ on all faces). The function $\psi$ is Prandtl's stress function of the torsion problem \cite{timoshenko1970}. Hence, for any thickness,
\begin{equation}
\chi\to-\frac{Q}{\lambda^2},\qquad Q=\frac{1}{S}\int_S\psi\,dA,\label{eq:prismweak}
\end{equation}
with $Q=a^2/8$ for a circle [Eq.~(\ref{eq:weak})] and $Q=0.035144\,w^2$ for a square (from the torsion series \cite{timoshenko1970}). By Saint-Venant's inequality \cite{polya1951}, the circle has the largest $Q$ for a given area. The cylinder with the same $\chiz$ and $R$ instead tends to $a_e^2/(8\lambda^2)$, which is $6$--$9\%$ too small for a square with $d/w\ge0.05$. No single cylinder satisfies both limits. This is so even for an infinitely long square bar of width $w$, for which $\chi(\lambda)$ follows from the Fourier series of the two-dimensional London problem: the infinite cylinder with the same $R=w/4$ has $a=w/2$, and the one with the same weak-screening limit has $a=\sqrt{8Q}=0.530\,w$. A radius midway between them, $a=0.515\,w$, reproduces $\chi/\chiz$ of the bar to better than $0.01$ at all $\lambda$. For $w=4$~mm this gives $a=2.06$~mm, the infinite cylinder shown for reference in Figs.~\ref{fig:cuboid3D} and~\ref{fig:CF}.

We therefore let the cylinder change with $\lambda$, keeping $\chiz$ fixed, so that its $|\chi|$ equals that of the cuboid at every $\lambda$. Its radius changes from $a_e$ to $a_w=\sqrt{8Q}$ ($0.530\,w$ for a square) as
\begin{equation}
a(\lambda)=a_e+(a_w-a_e)\,D(\lambda),\qquad D=1-\chi/\chiz,\label{eq:alam}
\end{equation}
where $D$ is the deficit of the $(a_e,d_e)$ cylinder; at every $\lambda$ the thickness is adjusted to keep $\chiz$. The deficit is a natural interpolation variable: it measures how far the field has entered, from $D\approx\lambda/R$ to $D\to1$. Equation~(\ref{eq:alam}) keeps $\chiz$, keeps $R$ to first order in $\lambda$, makes the weak-screening limit exact, and has no free parameter. For thin plates the radius is $a_{\rm loc}(\Lambda^*)$ with $d_e=d$ (Sec.~\ref{sec:ecm}), which carries the response from $\lambda\ll d$ through the Pearl regime to the weak-screening limit. The $\lambda$ dependence of the radius is physical: as $\lambda$ grows, the screening current moves from the edges into the interior. It amounts to $4\%$ in $a$ for thin plates and $3$--$5\%$ for thick squares ($6$--$9\%$ in the weak-screening amplitude $\propto a^2$), so a fixed radius underestimates $|\chi|$ by up to $9\%$ near $T_c$ (Table~\ref{tab:cuboid}). We call this mapping the equivalent-cylinder mapping (ECM). Together with the ALS of Sec.~\ref{sec:als} it gives $\chi(\lambda)$ of a cuboid at all $\lambda$.

\subsection{Test against three-dimensional solutions}\label{sec:test}
The ECM could not have been built, or trusted, without independent solutions to the full 3D problem. We solved Maxwell's equations with COMSOL finite elements, using the purely imaginary conductivity $\sigma=-i/(\mu_0\lambda^2\omega)$, for $4\times4$~mm$^2$ cuboids with $d$ from $0.1~\mu$m to $10$~mm over the entire range of $\lambda$ [Fig.~\ref{fig:cuboid3D}(b)]. As a check of mesh convergence, we also computed three cuboids of the same shape, $d/w=2.5\times10^{-3}$, with $w=2$, $4$, and $8$~mm on independently built meshes. Since the London problem has no length other than $\lambda$, they must fall on one curve versus $2\lambda/w$, and they do [Fig.~\ref{fig:cuboid3D}(a)]. The runs for $d=1~\mu$m, $10~\mu$m, $100~\mu$m, $1$~mm, $4$~mm (a cube, not shown in the figure), and $10$~mm are quantitatively compared with the ECM in Table~\ref{tab:cuboid}. The thinnest run, $d=0.1~\mu$m, agrees with the ECM in $\chi/\chiz$ but exceeds the exact limit, Eq.~(\ref{eq:prismweak}), by $8\%$ for $\lambda\gtrsim200~\mu$m, whereas the ECM reproduces that limit; this run is therefore not used for the quantitative comparison. The thickest sample, $d/w=2.5$, with $|\chiz|=1.27$ and $R\simeq0.2\,w$, is approaching the long-bar limit, $|\chiz|=1$ and $R=w/4$.

\begin{table}[tbh]
\caption{Three-dimensional London solutions (COMSOL) for $4\times4$~mm$^2$ cuboids of thickness $d$, field along $d$, compared with the ECM. Columns: $|\chiz|$, and the largest relative difference of $|\chi|$ for $1~\mu{\rm m}\le\lambda\le10~\mu$m and for $30~\mu{\rm m}\le\lambda\le2.75$~mm. In parentheses: the cylinder with fixed $(a_e,d_e)$. For $d=10~\mu$m the point at $\lambda=2.75$~mm is left out because it exceeds the exact limit, Eq.~(\ref{eq:prismweak}), by $5\%$; for $d=1~\mu$m the upper limit is $1$~mm, above which the three-dimensional points are noisy.}
\label{tab:cuboid}
\begin{ruledtabular}
\begin{tabular}{lcccc}
$d$ & $|\chiz|$ (3D) & $|\chiz|$ (ECM) & $\lambda\le10~\mu$m & $\lambda\ge30~\mu$m\\
\hline
1~$\mu$m & 1830.5 & 1819.9 & $0.6\%$ & $0.7\%$\\
10~$\mu$m & 185.10 & 184.66 & $0.3\%$ & $0.3\%$\\
100~$\mu$m & 20.195 & 20.331 & $0.6\%$ & $0.6\%$\\
1~mm & 3.2559 & 3.2589 & $0.1\%$ & $0.2\%$ ($6.1\%$)\\
4~mm & 1.6371 & 1.6376 & $0.4\%$ & $0.3\%$ ($7.3\%$)\\
10~mm & 1.2659 & 1.2718 & $0.4\%$ & $0.4\%$ ($8.7\%$)\\
\end{tabular}
\end{ruledtabular}
\end{table}

These solutions served three purposes. First, they showed that the fixed cylinder, although exact at small $\lambda$, underestimates $|\chi|$ by $4$--$9\%$ for $\lambda\gtrsim0.1\,w$ in thick samples. No $\lambda=0$ calculation can reveal this error, and it led to Eq.~(\ref{eq:alam}). Second, they selected the form of Eq.~(\ref{eq:alam}). With it, $|\chi|$ agrees with the three-dimensional solutions to $0.2$--$0.4\%$ in the thick regime from $\lambda=30~\mu$m to $2.75$~mm, and to $0.3$--$0.7\%$ in the thin regime at all $\lambda$ (this is the difference in $\chiz$). Using $D^{1/2}$ or $D^2$ instead of $D$ is two to four times worse. Two more solutions ($d=0.2$ and $2$~mm), not used in this choice, agree to $0.1\%$ for $\lambda\ge1$~mm. Third, the cube gives $|\chiz|=1.6371$, an independent confirmation of the boundary-integral value, $1.6376$. The checks also worked the other way: the exact limits, Eqs.~(\ref{eq:cube}) and (\ref{eq:prismweak}), tested the three-dimensional calculations themselves and showed where they are reliable. At small $\lambda$ a three-dimensional mesh resolves $\chi$ but not the London layer. For $\lambda\lesssim3$--$10~\mu$m the computed deficit falls below the exact asymptote $\lambda/R$ (for the cube, $R=w/6$: $4.8\times10^{-4}$ instead of $1.5\times10^{-3}$ at $\lambda=1~\mu$m). The two approaches therefore complement each other. The mapping gives the exact small-$\lambda$ behavior, which determines $\Delta\lambda(T)$ at low temperature, and the three-dimensional solutions check it at large $\lambda$, where it is least certain.

\subsection{Closed forms for cuboids}\label{sec:cf}
The ECM needs a numerical solver. For quick estimates and for fitting data we summarize it by explicit formulas. They were fitted to the ECM (not directly to the three-dimensional solutions) for $1\le l/w\le2$ and $10^{-6}\le\tilde\delta=d/w\le2.5$. With $u=\ln\tilde\delta$ and $s=1-w/l$, the coefficients are listed in Table~\ref{tab:closed}. The geometry enters through three numbers. The ideal susceptibility, normalized to $wld$, is
\begin{align}
|\chiz|=1+\frac{K}{\tilde\delta}\Big[1&+(p_0+p_3s)\,\tilde\delta\ln\Big(1+\frac{p_1}{\tilde\delta}\Big)\nonumber\\
&+(p_2+p_4s)\,\tilde\delta+p_5\tilde\delta^2\Big],\label{eq:chi0box}
\end{align}
with $K=(\pi/4)[1-0.548\,w/l+0.126\,(w/l)^2]$, so that $K/\tilde\delta=m_0/(Hwld)$ is the exact thin-plate limit. The effective dimension is
\begin{align}
\frac{w}{R}&=(r_0+r_1s+r_2s^2)\,L+r_3+r_4s+r_5s^2\nonumber\\
&\quad+(r_6+r_7s)\,\tilde\delta L+r_8\tilde\delta\qquad(\tilde\delta<0.05),\label{eq:Rbox}\\
\frac{w}{R}&=r_0+r_1s+r_2s^2+(r_3+r_4s)\,u\nonumber\\
&\quad+(r_5+r_6s)\,u^2+r_7u^3+\frac{r_8}{\tilde\delta}\qquad(\tilde\delta\ge0.05),\nonumber
\end{align}
with $L=\ln(1/\tilde\delta)$. The thin form contains the logarithm of Eq.~(\ref{eq:etathin}), and for the cube Eq.~(\ref{eq:Rbox}) gives $w/6$ to $0.1\%$. The torsion constant, from three terms of its series \cite{timoshenko1970},
\begin{equation}
Q=\frac{w^2}{12}\Big[1-\frac{192\,w}{\pi^5\,l}\sum_{n=1,3,5}\frac{\tanh(n\pi l/2w)}{n^5}\Big],\label{eq:Jbox}
\end{equation}
is accurate to $10^{-4}$. Compared with the ECM, $|\chiz|$ is reproduced to $0.04\%$ (thin) and $0.3\%$ (thick), and $R$ to $0.1\%$ and $0.25\%$. The two fits satisfy Eq.~(\ref{eq:Rboxexact}) only to about $1\%$, so $R$ should be taken from Eq.~(\ref{eq:Rbox}). At $\tilde\delta=0.05$ the thin and thick forms differ by at most $0.25\%$ in $|\chiz|$ and by $0.3$--$1.6\%$ in $R$, most for $l/w=2$; the equivalent cylinder of Eq.~(\ref{eq:box}) lies between them. If $R$ itself is needed for $0.04\le\tilde\delta\le0.06$, the mean of the two forms is the better choice (within $0.2\%$ of the equivalent cylinder at $\tilde\delta=0.05$ and $0.6\%$ over this range). In Eq.~(\ref{eq:Dthin}) below, however, the thin form must be used, without averaging, up to $\tilde\delta=0.1$, where it is within $2.5\%$ of the equivalent cylinder.

\textit{Range.} The fits cover $1\le l/w\le2$. For more elongated plates they should not be extrapolated. In three-dimensional COMSOL solutions for cuboids with a $4$~mm edge, $d=0.5$~mm, and the third edge between $0.5$ and $10$~mm, Eq.~(\ref{eq:chi0box}) is within $0.4\%$ for $l/w\le2.5$, but it is $1.5\%$, $2.9\%$, and $6\%$ too low for $l/w=2.7$, $4$, and $8$. We have not tested $R$ and the deficit beyond $l/w=2$.

With these and the exact limits $\chi/\chiz\to1-\lambda/R$ and $\chi\to-Q/\lambda^2$ we build three closed forms. The \textit{small-$\lambda$ closed form} (CF-small) covers the range that matters for $\Delta\lambda(T)$, $\lambda\le0.02\,w$. For $\tilde\delta\ge0.1$ the deficit $D=1-\chi/\chiz$ is
\begin{equation}
D=\frac{\lambda}{R}-c\Big(\frac{\lambda}{w}\Big)^{4/3}+b\Big(\frac{\lambda}{w}\Big)^2,\label{eq:Dthick}
\end{equation}
with $c=c_0+c_1u+c_2u^2+c_3s$ and $b=b_0+b_1u+b_2s$. This is the three-term form of Eq.~(\ref{eq:thick}) with the cuboid edge coefficient. For $\tilde\delta<0.1$ the deficit follows Eq.~(\ref{eq:matched}),
\begin{equation}
D=\Lambda_sB\ln\Big(1+\frac{\ell}{\epsilon}\Big)\Big(1+q\frac{\Lambda_s}{w}\Big),\qquad \ell=\epsilon_0\big[e^{1/(RB)}-1\big],\label{eq:Dthin}
\end{equation}
with $B=(B_0+B_1s)/w$ and with $R$ from the thin form of Eq.~(\ref{eq:Rbox}). It is used for $\Lambda_s\le0.02\,w$ if $\tilde\delta<0.05$ and for $\lambda\le0.02\,w$ if $0.05\le\tilde\delta<0.1$. This choice of $\ell$ gives $D\to\lambda/R$ for $\lambda\ll d$ and $D\to\Lambda B\ln(\ell/0.053\Lambda)$ in the Pearl regime. Here $\Lambda_s=\lambda\coth(d/2\lambda)$, $\epsilon_0=d\,e^{-\pi}/(4\pi)$, and the rim length of Sec.~\ref{sec:cylcf} is approximated by
\begin{equation}
\frac{2\epsilon}{d}=\frac{e^{-\pi}}{2\pi}\,\frac{1+0.7145\,y^{1/3}}{1+(y/0.7436)^{1.579}}+0.0529\,\frac{y\coth(1/y)\,y^{m}}{y^{m}+1.725^{m}},\label{eq:epsfit}
\end{equation}
with $y=2\lambda/d$ and $m=1.584$ ($1.2\%$). It tends to $\epsilon=0.0529\,\Lambda_s$ for $y\to\infty$ and should be used at all $y$.

The boundary between Eqs.~(\ref{eq:Dthick}) and (\ref{eq:Dthin}) is at $\tilde\delta=0.1$, not at $0.05$ as for the other closed forms, because Eq.~(\ref{eq:Dthick}) contains only $\lambda/w$. When $\lambda$ approaches $d$, the slope $dD/d\lambda$ increases again, as in the Pearl regime, and an expansion in $\lambda/w$ cannot follow it. Equation~(\ref{eq:Dthin}) contains $\lambda/d$ explicitly. This was found by H.~Wang, who compared the slope of the closed form with his three-dimensional solution for $l/w=1.99$ and $d/w=0.051$ \cite{wangPC}. At $\lambda/w=0.019$ he obtained $-d|\chi|/d(\lambda/w)=125.1$, in agreement with the ECM ($126$). There Eq.~(\ref{eq:Dthick}), with the mean of the two forms of $R$, would give $104.7$ and overestimate a small $\Delta\lambda$ by $19.5\%$ relative to his solution, whereas Eq.~(\ref{eq:Dthin}) gives $122.1$, i.e., an error of $2.5\%$. For $0.05\le\tilde\delta<0.1$ and $\lambda\le0.02\,w$, Eq.~(\ref{eq:Dthin}) reduces the largest error from $8.4\%$ to $2.1\%$ in $D$ and from $24\%$ to $5\%$ in $\Delta\lambda$.

Over the whole range of $\lambda$, the two exact limits, $D\to X$ at small $\lambda$ and $\chi\to-Q/\lambda^2$ at large $\lambda$, are joined by the \textit{two-limit interpolant} (CF-full),
\begin{equation}
\frac{\chiz}{\chi}=1+X+Y+g_1(XY)^{1/2}+g_2(X^2Y)^{1/3}+g_3(XY^2)^{1/3},\label{eq:padebox}
\end{equation}
with $Y=|\chiz|\lambda^2/Q$. For $\tilde\delta\ge0.05$, $X=\lambda/R$; for $\tilde\delta<0.05$, $X$ is Eq.~(\ref{eq:Dthin}) without the last factor (with its own $B_0$, $B_1$). (Here the boundary remains at $\tilde\delta=0.05$, and $R$ is taken from the form of Eq.~(\ref{eq:Rbox}) for the given $\tilde\delta$.) The cross terms vanish faster than $X$ at small $\lambda$ and faster than $Y$ at large $\lambda$. Their coefficients $g_i$ are the same for all geometries within each regime.

\begin{table*}[tbh]
\caption{Coefficients of Eqs.~(\ref{eq:chi0box})--(\ref{eq:padebox}). The columns refer to $|\chiz|$, $R$, and Eq.~(\ref{eq:padebox}). For the small-$\lambda$ deficit the boundary is at $\tilde\delta=0.1$: Eq.~(\ref{eq:Dthin}), with the thin $r_{0\dots8}$, is used for $\tilde\delta<0.1$ and Eq.~(\ref{eq:Dthick}) for $\tilde\delta\ge0.1$.}
\label{tab:closed}
\begin{ruledtabular}
\begin{tabular}{lll}
& $\tilde\delta<0.05$ & $\tilde\delta\ge0.05$\\
\hline
$p_{0\dots5}$ & $0.90518$, $0.14094$, $0.89729$, & $0.74588$, $0.58779$, $0.07209$,\\
& $-0.38060$, $0.04078$, $-1.57178$ & $-0.17471$, $0.05555$, $-0.01508$\\
$r_{0\dots8}$ & $1.90433$, $-0.97889$, $0.32292$, & $6.03171$, $-2.44781$, $0.31854$,\\
& $6.13933$, $-2.07234$, $0.49619$, & $-1.30951$, $0.33074$, $0.25722$,\\
& $-5.56702$, $1.57091$, $8.2106$ & $-0.10439$, $0.01497$, $-0.02506$\\
Eq.~(\ref{eq:Dthick}) & & $c_{0\dots3}=0.7703$, $-0.4651$, $0.1038$, $-0.3573$\\
& & $b_{0\dots2}=-13.1246$, $3.1197$, $11.8203$\\
Eq.~(\ref{eq:Dthin}) & $B_{0,1}=1.8951$, $-0.8215$; $q=-3.1532$ & \\
Eq.~(\ref{eq:padebox}) & $B_{0,1}=2.0838$, $-0.8538$ & \\
& $g_{1,2,3}=0.6163$, $-1.1479$, $-0.0754$ & $g_{1,2,3}=-1.7966$, $0.5768$, $0.7318$\\
\end{tabular}
\end{ruledtabular}
\end{table*}

\textit{Accuracy.} Equation~(\ref{eq:Dthick}) gives $D$ to $0.3$--$0.5\%$ for $\lambda\le0.002\,w$ (for the cube, $0.1\%$ up to $\lambda=10~\mu$m). Equation~(\ref{eq:Dthin}) gives $D$ to $1.5\%$ for $\tilde\delta<0.05$ and to $2.1\%$ for $0.05\le\tilde\delta<0.1$; at small thickness this is limited by the reference itself at $\lambda\ll d$, where Eq.~(\ref{eq:Dthin}) reduces to $\lambda/R$ by construction. For a typical window $\lambda_0\le\lambda\le5\lambda_0$, $\lambda_0=0.02$--$2~\mu$m, on a millimeter-size sample, these numbers are the errors in $\Delta\lambda$ due to the formulas. The two-limit interpolant, Eq.~(\ref{eq:padebox}), gives $|\chi|$ to $0.5\%$ for $\lambda\le0.01\,w$ and to $2\%$ (thick) or $3\%$ (thin) at all $\lambda$. It agrees with the three-dimensional solutions of Table~\ref{tab:cuboid} to $1.6$--$2.6\%$. Its deficit at small $\lambda$, however, is off by $2$--$7\%$ for thick samples and by up to $26\%$ for plates at $\Lambda_s\ll w$. There $D$ is small, so the error does not appear in $\chi$, and Eqs.~(\ref{eq:Dthick}) and (\ref{eq:Dthin}) should be used. We therefore combine the two into the \textit{composite closed form} (CF). It uses Eq.~(\ref{eq:Dthin}) for $\tilde\delta<0.1$ and Eq.~(\ref{eq:Dthick}) for $\tilde\delta\ge0.1$ up to $x=0.02$, where $x=\Lambda_s/w$ for $\tilde\delta<0.05$ and $x=\lambda/w$ for $\tilde\delta\ge0.05$, and switches smoothly (in $\ln\lambda$) to Eq.~(\ref{eq:padebox}) by $x=0.06$. (Beyond $0.02\,w$ the small-$\lambda$ forms lose accuracy, to $4\%$ (thin) and $7\%$ (thick) in $D$ at $0.04\,w$.) Explicitly,
\begin{equation}
\frac{\chi}{\chiz}=\big[1-f(x)\big]\big(1-D\big)+f(x)\,\Big(\frac{\chi}{\chiz}\Big)_{\rm (\ref{eq:padebox})},\label{eq:best}
\end{equation}
\begin{equation}
f(x)=\begin{cases}0, & x\le x_1,\\ 3\zeta^2-2\zeta^3, & x_1<x<x_2,\\ 1, & x\ge x_2,\end{cases}\qquad \zeta=\frac{\ln(x/x_1)}{\ln(x_2/x_1)},\label{eq:blend}
\end{equation}
where $D$ is Eq.~(\ref{eq:Dthin}) or (\ref{eq:Dthick}), $x_1=0.02$, and $x_2=0.06$. Both $f$ and $df/dx$ are continuous, so the curve and its slope join without a kink. The blend, however, carries the difference between the two forms, up to $10\%$ in $D$ inside the window, into the slope of $\chi(\lambda)$. For $4\times4$~mm$^2$ samples with $d=10$~nm to $10$~mm, the CF reproduces the ECM to $1.9\%$ in $\chi$ at all $\lambda$ (Fig.~\ref{fig:CF}). Its deficit is accurate to $0.8\%$ for $\chi/\chiz>0.9$, and to $2.6\%$ (plates) or $5\%$ (thick samples) for $\chi/\chiz>0.5$. It is the closed form to use for $\chi(\lambda)$ at all $\lambda$, and for $\Delta\lambda$ for $x\le0.02$. For $x\le0.02$, $\Delta\lambda$ between two values with $\lambda_2/\lambda_1\simeq1.4$ is accurate to $3\%$ relative to the ECM, also for geometries between those used in the fits; for an infinitesimal change close to $x=0.02$ the error reaches $5\%$. Inside the blend window the slope error matters. For the $108$ geometries to which the closed forms were fitted, $\Delta\lambda$ between neighboring points ($\lambda_2/\lambda_1=1.38$) is in error by up to $15$--$17\%$ for $0.02<x<0.06$ and by up to $5\%$ beyond, although $|\chi|$ is everywhere within $2\%$. Such errors inside the blend window were first pointed out by H.~Wang, who compared the closed form with his three-dimensional solution \cite{wangPC}. For $\Delta\lambda$ at $x>0.02$ the ECM should be used. Note that for a bulk crystal the window $\lambda_0\le\lambda\le5\lambda_0$ corresponds to $\lambda/w\lesssim10^{-3}$, deep in the small-$\lambda$ regime. For millimeter samples the crossover $\lambda\sim w$, where Eq.~(\ref{eq:padebox}) is needed, is reached only within $\sim10^{-5}$ of $T_c$. For films it lies well inside the measured range.

\subsection{Minimal closed form}\label{sec:cfmin}
\begin{figure}[b]
\includegraphics[width=8.6cm]{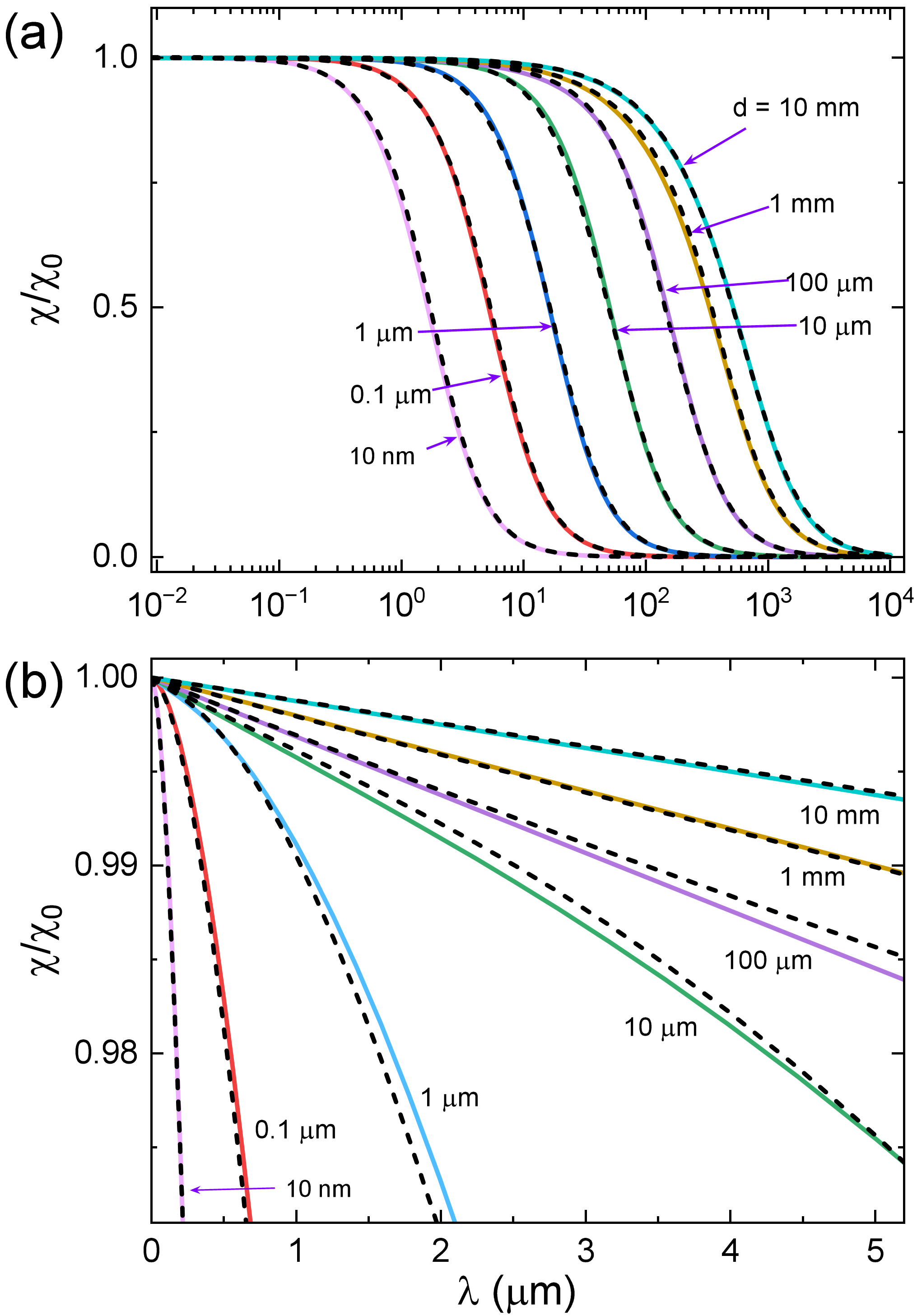}
\caption{Minimal closed form (CF-min), Eqs.~(\ref{eq:cfmin}) and (\ref{eq:cfmingeo}) (black dashed lines), compared with the ECM (solid colored lines) for the samples of Fig.~\ref{fig:CF}: (a)~logarithmic $\lambda$ scale; (b)~linear scale near $\chi/\chiz=1$. The differences visible in (b) for thin samples are the deficit error of CF-min.}
\label{fig:CFmin}
\end{figure}

For planning experiments, or wherever a few percent are enough, Eq.~(\ref{eq:padebox}) can be reduced to one cross term and one small-$\lambda$ formula valid for films, plates, and thick samples alike:
\begin{equation}
\begin{split}
\frac{\chiz}{\chi}&=1+X+Y-0.1358\sqrt{XY},\\
X&=\Lambda_sB\ln\Big(1+\frac{\ell}{\epsilon_0+0.0529\,\Lambda_s}\Big),
\end{split}\label{eq:cfmin}
\end{equation}
with $Y=|\chiz|\lambda^2/Q$, $B=(2.4953-1.0126\,s)/w$, and $\ell=\epsilon_0[e^{1/(RB)}-1]$ as in Eq.~(\ref{eq:Dthin}). The denominator $\epsilon_0+0.0529\,\Lambda_s$ replaces the rim length of Eq.~(\ref{eq:epsfit}), so $X\to\lambda/R$ for $\lambda\ll d$ and $X$ takes the Pearl form for $\lambda\gg d$. The geometry enters through simplified versions of Eqs.~(\ref{eq:chi0box})--(\ref{eq:Jbox}),
\begin{equation}
\begin{split}
|\chiz|&=1+\frac{K}{\tilde\delta}\Big[1+0.64\,\tilde\delta\ln\Big(1+\frac{0.849}{\tilde\delta}\Big)\Big],\\
\frac{w}{R}&=3.45-1.247\,s+(1.963-0.771\,s)\ln\Big(1+\frac{2.776}{\tilde\delta}\Big),\\
Q&=\frac{w^2}{12}\Big[1-0.630\,\frac wl+0.052\Big(\frac wl\Big)^5\Big],
\end{split}\label{eq:cfmingeo}
\end{equation}
which give $|\chiz|$, $R$, and $Q$ to $0.8\%$, $2.6\%$, and $0.5\%$. Equation~(\ref{eq:cfmin}) reproduces $|\chi|$ of the ECM to $4.6\%$ for $\tilde\delta<0.05$ and $3.8\%$ for thicker samples at all $\lambda$ (Fig.~\ref{fig:CFmin}). Its deficit at small $\lambda$ is off by up to $12\%$ for films and $4\%$ for thick samples, so CF-min is not meant for $\Delta\lambda$; the composite CF should be used there.

\subsection{Scaling and sample size}\label{sec:scaling}
Geometrically similar samples have the same $\chi/\chiz$ at the same $\lambda/w$: $\chi/\chiz=F(\lambda/w;\,d/w,\,l/w)$. The right variable is the Pearl length for thin plates of different thicknesses, $\Lambda/w=2\lambda^2/(dw)$, because for $\lambda\gg d$ a plate responds like a sheet. Squares with $d/w\le3\times10^{-3}$ follow one curve to $2\%$ ($5\%$ for $d/w\le10^{-2}$). The response drops to half at $\Lambda\simeq0.13\,w$, that is, at $\lambda_{1/2}\simeq0.25\sqrt{wd}$ ($50~\mu$m for $4$~mm$\times10~\mu$m, $2.7~\mu$m for $4$~mm$\times30$~nm). This sets the range of $\lambda$ over which a film of a given size gives a usable signal. For thick samples, $\lambda_{1/2}/w\approx0.05$, $0.08$, and $0.12$ at $d/w=0.05$, $0.25$, and $1$.

\section{Extracting $\lambda(T)$ from measurements}\label{sec:calib}
Table~\ref{tab:summary} lists the formulas to use for thin and thick samples of both shapes.

\begin{table*}[tbh]
\caption{Which expression to use. Cuboid: $w\times l\times d$ with $w\le l$, $1\le l/w\le2$, field along $d$, $\tilde\delta=d/w$. Cylinder: radius $a$, thickness $d$, $\delta=d/(2a)$. Accuracies are relative to the ECM (cuboids) and the ALS (cylinders). For the deficit $D=1-\chi/\chiz$ they are relative errors of $D$. For cuboids they carry over to $\Delta\lambda$ only for $\lambda$ (thick) or $\Lambda_s$ (thin) $\le0.02\,w$, where the error of $\Delta\lambda$ is within $3\%$ ($5\%$ for an infinitesimal change near $0.02\,w$), and, for thin cylinders, outside $0.33\lesssim\lambda/d\lesssim0.46$ (Secs.~\ref{sec:cylcf} and~\ref{sec:cf}).}
\label{tab:summary}
\begin{ruledtabular}
\begin{tabular}{p{2.6cm}p{3.5cm}p{3.5cm}p{3.5cm}p{3.5cm}}
& \multicolumn{2}{c}{cuboid} & \multicolumn{2}{c}{cylinder}\\
quantity & thin, $\tilde\delta<0.05$ & thick, $\tilde\delta\ge0.05$ & thin, $\delta<0.03$ & thick, $\delta\ge0.03$\\
\hline
\raggedright $|\chiz|=1/(1-N)$ & \raggedright Eq.~(\ref{eq:chi0box}), $0.04\%$ & \raggedright Eq.~(\ref{eq:chi0box}), $0.3\%$ & \raggedright Eq.~(\ref{eq:chi0fit}), $0.01\%$ & \raggedright Eq.~(\ref{eq:chi0fit}), $0.01\%$\tabularnewline
\raggedright $R$ (slope at $\lambda\to0$) & \raggedright Eq.~(\ref{eq:Rbox}), $0.1\%$ & \raggedright Eq.~(\ref{eq:Rbox}), $0.25\%$; cube $w/6$ & \raggedright Eq.~(\ref{eq:etafit}), $0.04\%$; limits Eqs.~(\ref{eq:etathin}), (\ref{eq:eta2}) & \raggedright Eq.~(\ref{eq:etafit}), $0.04\%$; exact: Eq.~(\ref{eq:Rfaces})\tabularnewline
\raggedright $Q$ ($\chi\to-Q/\lambda^2$) & \raggedright Eq.~(\ref{eq:Jbox}), $10^{-4}$ & \raggedright Eq.~(\ref{eq:Jbox}), $10^{-4}$ & \raggedright $a^2/8$, exact & \raggedright $a^2/8$, exact\tabularnewline
\raggedright small-$\lambda$ deficit $D$ (for $\Delta\lambda$) & \raggedright Eq.~(\ref{eq:Dthin}) with Eq.~(\ref{eq:epsfit}); $1.5\%$ for $\Lambda_s\le0.02\,w$ & \raggedright $\tilde\delta\ge0.1$: Eq.~(\ref{eq:Dthick}); $0.3$--$0.5\%$ for $\lambda\le0.002\,w$, $1.6\%$ to $0.02\,w$. $\tilde\delta<0.1$: Eq.~(\ref{eq:Dthin}) with the thin $R$; $2.1\%$ to $0.02\,w$ & \raggedright Eq.~(\ref{eq:matched}) with $\epsilon$ of Eq.~(\ref{eq:epsfit}); $0.6\%$ for $\Lambda_s\le3\times10^{-3}a$, and to $10^{-2}a$ with the factor $(1-2.2\,\Lambda_s/a)$ & \raggedright Eq.~(\ref{eq:thick}); $0.3$--$0.5\%$ for $\lambda\le\min(0.1a,0.2d)$\tabularnewline
\raggedright $R_{\rm loc}$ in Eq.~(\ref{eq:dlambda}) & \raggedright $(dD/d\lambda)^{-1}$ from Eq.~(\ref{eq:Dthin}) & \raggedright $\tilde\delta\ge0.1$: Eq.~(\ref{eq:Rlocbox}); $\tilde\delta<0.1$: $(dD/d\lambda)^{-1}$ from Eq.~(\ref{eq:Dthin}) & \raggedright $(dD/d\lambda)^{-1}$ from Eq.~(\ref{eq:matched}), or Ref.~\cite{prozorov2026films} & \raggedright Eq.~(\ref{eq:Rloc})\tabularnewline
\raggedright $\chi(\lambda)$, all $\lambda$ & \raggedright composite CF, Eqs.~(\ref{eq:best}), (\ref{eq:blend}): $\chi$ to $2\%$, $D$ to $2.3\%$ for $\chi/\chiz>0.9$; $\Delta\lambda$ only for $\Lambda_s\le0.02\,w$; estimate: CF-min, Eq.~(\ref{eq:cfmin}), $4.6\%$ & \raggedright composite CF, Eqs.~(\ref{eq:best}), (\ref{eq:blend}): $\chi$ to $2\%$, $D$ to $2.1\%$ for $\chi/\chiz>0.9$; $\Delta\lambda$ only for $\lambda\le0.02\,w$; estimate: CF-min, Eq.~(\ref{eq:cfmin}), $3.8\%$ & \raggedright film closed form of Ref.~\cite{prozorov2026films}, $1.1\%$ in $D$ for $\lambda\ge10^{-3}a$; not for $\Delta\lambda$ at $0.33\lesssim\lambda/d\lesssim0.46$ & \raggedright ALS ($0.05\%$); Eq.~(\ref{eq:padebox}) with $X=\lambda/R$, $Q=a^2/8$ and the thick $g_i$ of Table~\ref{tab:closed}: $2.2\%$ in $\chi$\tabularnewline
\raggedright equivalent cylinder & \raggedright $d_e=d$, $a_e=a_{\rm loc}(\Lambda^*)$; $|\chiz|$ from Eq.~(\ref{eq:rectchi0}) & \raggedright Eqs.~(\ref{eq:box}), (\ref{eq:boxfit}): $|\chiz|$, $R$ to $0.2\%$ & \raggedright --- & \raggedright ---\tabularnewline
\end{tabular}
\end{ruledtabular}
\end{table*}

Consider a whole-sample measurement in which the signal shift from the normal state is proportional to the susceptibility,
\begin{equation}
\Delta S(T)\equiv S(T_c)-S(T)=G\,|\chi(T)|,\label{eq:dS}
\end{equation}
where $G$ is an apparatus constant (for a tunnel-diode resonator, $G=f_0V/2V_c$, with $V_c$ the effective coil volume \cite{prozorov2000,prozorov2021}).

\textit{Step 1: geometry.} For a cuboid $w\times l\times d$ (with $w\le l$, $1\le l/w\le2$) compute $\tilde\delta=d/w$ and $s=1-w/l$, and then $|\chiz|$ from Eq.~(\ref{eq:chi0box}), $R$ from Eq.~(\ref{eq:Rbox}), and $Q$ from Eq.~(\ref{eq:Jbox}), with the coefficients of Table~\ref{tab:closed}. (The usual cylinder of equal perimeter overestimates $R$, and hence $\Delta\lambda$, by $20$--$39\%$.) For $d/w\ge0.05$ a simpler route is to replace the cuboid by the cylinder with $a_e=1.0135\,wl/(w+l)$ and $d_e=0.937\,d$ (Sec.~\ref{sec:ecm}) and to use the cylinder formulas below with $V=wld$; this gives $|\chiz|$ to $1.8\%$ and $R$ to $2.6\%$. For a cylinder, measure $a$ and $d$ and compute $\delta=d/(2a)$, $|\chiz|$ from Eq.~(\ref{eq:chi0fit}), $\eta$ from Eq.~(\ref{eq:etafit}), and $c$, $b$ from Eqs.~(\ref{eq:cfit}) and (\ref{eq:bfit}). Above $\lambda\approx0.1\,w$, which only matters close to $T_c$, use the composite closed form, Eq.~(\ref{eq:best}), or the ECM. If the sample volume is known better than its dimensions (for example, from its mass), $N$ can be checked against a dc magnetization measurement at low temperature, $N=1+VH/m$ \cite{prozorov2021}.

\textit{Step 2: the ideal signal.} Determine $\Delta S_0\equiv G|\chiz|$. One way is to pull the sample out of the coil at base temperature $T_0$, which gives $G|\chi(\lambda_0)|=\Delta S_0\,(1-\lambda_0/R+\dots)$. The other is to use the calculated $G$ and $|\chiz|$ from Step 1. For bulk samples, $\lambda_0/R\sim10^{-3}$, and the difference is below the accuracy of $\Delta S_0$ itself.

\textit{Step 3: normalized response.} At every temperature,
\begin{equation}
\widetilde\chi_{\rm exp}(T)=\frac{\Delta S(T)}{\Delta S_0}=\frac{\chi(\lambda(T))}{\chiz}.\label{eq:chiexp}
\end{equation}

\textit{Step 4: changes of $\lambda$.} $\Delta S_0$ is rarely known to better than $10^{-3}$, so for bulk samples the absolute $\lambda$ cannot be obtained from Eq.~(\ref{eq:chiexp}). The reliable quantity is $\Delta\lambda(T)=\lambda(T)-\lambda_0$. Expanding the deficit around $\lambda_0$ gives
\begin{equation}
\Delta\lambda(T)=R_{\rm loc}\,\frac{\Delta S(T_0)-\Delta S(T)}{\Delta S_0},\qquad R_{\rm loc}=\Big(\frac{dD}{d\lambda}\Big)^{-1}_{\lambda_0}.\label{eq:dlambda}
\end{equation}
For a cuboid with $d/w\ge0.1$, Eq.~(\ref{eq:Dthick}) gives
\begin{equation}
\frac{w}{R_{\rm loc}}=\frac{w}{R}-\frac43\,c\Big(\frac{\lambda_0}{w}\Big)^{1/3}+2b\,\frac{\lambda_0}{w},\label{eq:Rlocbox}
\end{equation}
with $R$ from Eq.~(\ref{eq:Rbox}) and $c$, $b$ from Table~\ref{tab:closed}; for $d/w<0.1$, $R_{\rm loc}$ follows from Eq.~(\ref{eq:Dthin}), by numerical differentiation, with the thin form of $R$. For a cylinder, Eq.~(\ref{eq:thick}) gives
\begin{equation}
\frac{a}{R_{\rm loc}}=\frac{1}{\eta}-\frac43\,c\,x_0^{1/3}+2b\,x_0,\qquad x_0=\frac{\lambda_0}{a}.\label{eq:Rloc}
\end{equation}
This needs only an estimate of $\lambda_0$: the correction terms are a few percent, and a $50\%$ error in $\lambda_0$ changes $R_{\rm loc}$ by at most $0.7\%$ for $x_0\le10^{-3}$ and $\delta\ge0.1$. When $\Delta\lambda$ is no longer small compared with $\lambda_0$, solve for $\lambda(T)$ directly from $\widetilde\chi(\lambda(T))=\widetilde\chi(\lambda_0)-[\Delta S(T_0)-\Delta S(T)]/\Delta S_0$, using Eq.~(\ref{eq:thick}) for cylinders or Eq.~(\ref{eq:best}) for cuboids, as long as $\lambda$ (thick) or $\Lambda_s$ (thin) stays below $0.02\,w$; beyond that, $\Delta\lambda$ should be taken from the ECM (Sec.~\ref{sec:cf}). The function is monotonic, and a few Newton steps starting from $\lambda=\lambda_0+\Delta\lambda$ of Eq.~(\ref{eq:dlambda}) are enough.

\textit{Step 5: superfluid density.} With $\lambda_0$ from an independent measurement (a low-$T_c$ coating \cite{prozorov2000b}, $\mu$SR, or optics), $\rho_s(T)=[\lambda_0/\lambda(T)]^2$.

\textit{Thin samples.} For cylinders with $\delta\lesssim0.03$, Eq.~(\ref{eq:thick}) holds only for $\lambda\ll d$. Instead, use the full closed form and the ratio protocol of Ref.~\cite{prozorov2026films} (Sec.~VII there), except for $\Delta\lambda$ at $0.33\lesssim\lambda/d\lesssim0.46$, where Eq.~(\ref{eq:matched}) should be used (Sec.~\ref{sec:cylcf}). With the factor $(1-2.2\,\Lambda_s/a)$, Eq.~(\ref{eq:matched}) can replace the film model for $\Lambda_s\le10^{-2}a$.

\textit{Error budget.} The relative error in $\Delta\lambda$ equals that in $R_{\rm loc}$. It has two sources. The geometric part is $\Delta R/R\simeq\Delta a/a+(\partial\ln\eta/\partial\ln\delta)\,\Delta\delta/\delta$, where $\partial\ln\eta/\partial\ln\delta$ lies between $0.07$ (thin) and $0.24$ ($\delta\approx0.4$), so the thickness matters little. The other part is the calibration of $\Delta S_0$. Using the fitted $\eta$ of Ref.~\cite{prozorov2021} instead of Eq.~(\ref{eq:etafit}) overestimates $\Delta\lambda$ by $7$--$10\%$ for $\delta=0.1$--$1$. Using the linear law without the corner term overestimates $a/R_{\rm loc}$ by the fraction $\tfrac43c\,\eta\,x_0^{1/3}$, for example $1.3\%$ for $\delta=0.3$ and $\lambda_0=3\times10^{-4}a$, and $3\%$ for $\delta=0.1$ and $\lambda_0=10^{-3}a$.

\section{Conclusions}
We have formulated closed-form analytic expressions for the magnetic susceptibility $\chi(\lambda)$ of superconducting cylinders and cuboids, in a form that experimentalists can use directly. (1)~They cover a wide range of thicknesses, from ultra-thin films ($d/w=10^{-6}$) to thick samples ($d/w=2.5$), and all $\lambda$ from the Meissner limit to $\lambda$ larger than the sample. (2)~They rest on accurate solutions. For cylinders, the effective dimension $R=V/[(1-N)\oint h_s^2dS]$ is an exact property of the ideal diamagnet, and a converged numerical solution (ALS) was checked against independent COMSOL calculations. For bodies with flat faces $R$ is not an independent quantity: it is the derivative of the ideal moment with respect to the sample dimensions, Eqs.~(\ref{eq:Rfaces}) and (\ref{eq:Rboxexact}), which for a thin disc also gives the exact $|\chiz|\simeq4/(3\pi\delta)+(4/\pi^2)\ln(\pi/\delta)$. For cuboids, the equivalent-cylinder mapping (ECM), with a radius that changes with $\lambda$, agrees with three-dimensional finite-element COMSOL solutions to better than $0.7\%$. (3)~Closed forms fitted to the ECM give $\chi(\lambda)$ to $2\%$ at all $\lambda$ and the small-$\lambda$ deficit, which determines $\Delta\lambda$, to $0.5$--$2\%$ for $\lambda$ (or $\Lambda_s$) $\le0.02\,w$ ($\Delta\lambda$ to $3$--$5\%$), beyond which $\Delta\lambda$ should be taken from the ECM; a minimal form gives $4$--$5\%$. (4)~For cuboids with $1\le l/w\le2$ these are given as explicit functions of $w$, $l$, and $d$. The customary cylinder of equal perimeter overestimates $R$, and hence $\Delta\lambda$, by $20$--$39\%$. For cylinders, the first correction to the linear law is $\propto\lambda^{4/3}$ because of the sharp rim, which gives a three-term formula accurate to $0.5\%$ for $\delta\gtrsim0.03$, while in the thin limit $R$ decreases only logarithmically, $a/R=(3/\pi)\ln(53.49a/d)$. For planning experiments, the response of a thin plate drops to half at $\lambda_{1/2}\simeq0.25\sqrt{wd}$, which sets the range of $\lambda$ over which a sample of given size gives a usable signal. The procedure of Sec.~\ref{sec:calib} combines these results to obtain $\Delta\lambda(T)$ and $\rho_s(T)$ from whole-sample measurements.

\begin{acknowledgments}
I thank Bicky Moirangthem (Iowa State University) for numerous helpful discussions. I thank Haoyu Wang (Tohoku University, Japan) for pointing out the decomposition of the linear-in-$\lambda$ term into the contributions of the faces and the side, Eq.~(\ref{eq:Rfaces}), for an independent calculation of $E(\delta)$, for an independent analytic derivation of its thin-disc limit, Eq.~(\ref{eq:Ethin}), for the second-order terms of Eq.~(\ref{eq:E2}), and for tests of the closed forms for $\Delta\lambda$ that revealed the limitations discussed in Secs.~\ref{sec:cylcf} and~\ref{sec:cf} and led to the present range of Eq.~(\ref{eq:Dthin}), all communicated privately \cite{wangPC}. 

This work was supported by the U.S. Department of Energy (DOE), Office of Science, Basic Energy Sciences, Materials Science and Engineering Division. Ames National Laboratory is operated for the U.S. DOE by Iowa State University under contract DE-AC02-07CH11358. Python coding, numerical fitting, and drafting of the corresponding parts of the manuscript were performed in collaboration with Claude (Anthropic, model Claude-Opus-5-5), an AI system, under the direction of the author, who verified all results, including independent three-dimensional COMSOL calculations, and took full responsibility for the content.
\end{acknowledgments}

%

\end{document}